\documentclass[%
 reprint,
 superscriptaddress,preprintnumbers,
 nofootinbib,
 amssymb,
 aps,
]{revtex4-2}

\usepackage[a4paper, margin=0.5in]{geometry}

\usepackage[utf8]{inputenc}
\usepackage{hyperref}
\usepackage{amsmath,amssymb,mathtools}
\usepackage{dsfont}
\usepackage{graphicx}
\usepackage[table]{xcolor}
\usepackage{colortbl}
\usepackage{url}
\usepackage[normalem]{ulem}
\usepackage{slashed}
\usepackage[capitalise, english]{cleveref}
\usepackage[noindentafter]{titlesec} 
\allowdisplaybreaks
\usepackage{comment}
\usepackage{bm}
\usepackage{booktabs}
\usepackage{physics}
\usepackage{ragged2e}
\usepackage{multirow}
\usepackage{makecell}
\usepackage{physics}
\usepackage{tikz-feynman}
\usepackage{lipsum}

\usepackage{siunitx}
\usepackage{xspace}
\usepackage{enumitem}
\usepackage{subcaption}

    \makeatletter
    \def\CT@@do@color{%
      \global\let\CT@do@color\relax
            \@tempdima\wd\z@
            \advance\@tempdima\@tempdimb
            \advance\@tempdima\@tempdimc
    \advance\@tempdimb\tabcolsep
    \advance\@tempdimc\tabcolsep
    \advance\@tempdima2\tabcolsep
            \kern-\@tempdimb
            \leaders\vrule
                    \hskip\@tempdima\@plus  1fill
            \kern-\@tempdimc
            \hskip-\wd\z@ \@plus -1fill }
    \makeatother

\usepackage{accents}
\DeclareMathSymbol{\widetildesym}{\mathord}{largesymbols}{"65}

\def\thesubsection{\arabic{section}.\arabic{subsection}}

\def\thesection{\arabic{section}}
\titleformat*{\subsubsection}{\normalfont \small \bfseries \boldmath}
\renewcommand{\paragraph}[1]{\vspace{.3em} \indent {\bfseries \boldmath #1 ---}\xspace }
\makeatletter
    \renewcommand{\p@subsection}{}
    \renewcommand{\p@subsubsection}{}
\makeatother

\colorlet{mylinkcolor}{red}
\colorlet{mycitecolor}{blue}
\colorlet{myurlcolor}{red}

\hypersetup{
  linkcolor  = mylinkcolor,
  citecolor  = mycitecolor,
  urlcolor   = myurlcolor,
  colorlinks = true
}
\newcommand{\daga}{^\dagger}

\DeclareUnicodeCharacter{2212}{\ensuremath{-}}

\newcommand{\marcanc}[1]{\begingroup\let\oldcref\cref\def\cref##1{\mbox{\oldcref{##1}}}\color{orange}\sout{#1}\endgroup}

\colorlet{redref}{red!30!violet}

\makeatletter

\newcommand{\supplementarytableofcontents}{%
  \section*{Contents}%
  \@starttoc{stoc}%
}

\newcommand{\startsupplementarytoc}{%
  \let\origaddcontentsline\addcontentsline
  \renewcommand{\addcontentsline}[3]{%
    \def\tempa{##1}%
    \def\tempb{toc}%
    \ifx\tempa\tempb
      \origaddcontentsline{stoc}{##2}{##3}%
    \else
      \origaddcontentsline{##1}{##2}{##3}%
    \fi
  }%
}

\makeatother

\begin{document}

\title{
\boldmath 
The unbearable lightness of the electron
}
\author{Lukas Born}
\email{lukas.born@unibe.ch}
\affiliation{Albert Einstein Center for Fundamental Physics, Institute for Theoretical Physics, University of Bern,  Sidlerstrasse 5, CH-3012 Bern, Switzerland}

\author{Marko Pesut}
\email{mp2296@cam.ac.uk}
\affiliation{PSI Center for Neutron and Muon Sciences, 5232 Villigen PSI, Switzerland}
\affiliation{DAMTP, University of Cambridge, Wilberforce Road, Cambridge CB3 0WA, United Kingdom}

\author{Alessandro Valenti}
\email{alessandro.valenti@uzh.ch}
\affiliation{Department of Physics, University of Basel, Klingelbergstrasse 82, CH-4056 Basel, 
Switzerland}
\affiliation{Physik-Institut, Universit\"at Z\"urich, CH-8057 Z\"urich, Switzerland}



\begin{abstract}

A large deviation in the electron Yukawa coupling first seen at a FCC-ee Higgs-pole run could point to a new naturalness problem in the flavor sector. We determine the irreducible radiative corrections to the electron mass 
within simplified renormalizable models capable of generating sizeable Yukawa enhancements
and quantify the minimum fine-tuning imposed by present and projected constraints. In minimal vectorlike lepton models the required tuning can exceed the effective theory estimate by orders of magnitude, with comparable tuning in the Higgs mass. A scalar singlet close in mass to the Higgs can yield an electron Yukawa tens of times its Standard Model value with less cancellation than the effective theory argument suggests.
\end{abstract}

{
\hypersetup{linkcolor=black, urlcolor=black}
\maketitle
}
\section{Introduction}
\label{sec:intro}

The couplings of the Higgs boson to the light Standard Model (SM) fermions remain among its least explored interactions. While the Yukawa couplings to heavier fermions are being progressively tested at the LHC and will be measured with increasing precision at the HL-LHC and FCC-ee, the tiny SM Yukawa couplings of the first generation make their direct determination considerably more challenging.
The electron stands out in this respect: it has the smallest Yukawa coupling among the charged SM fermions, and an $e^+e^-$ collider offers a unique possibility of accessing it directly. In particular, a dedicated FCC-ee run at $\sqrt{s}=m_h$ could exploit resonant $s$-channel Higgs production to probe the electron Yukawa coupling at the level of $\mathcal O(1)$ deviations from its SM value, with optimistic projected sensitivities around $|\kappa_e|\sim 1.6$ \cite{dEnterria:2021xij,FCC:2025lpp}, about two orders of magnitude beyond the current LHC bound $|\kappa_e|<240$ \cite{CMS:2022urr} and the HL-LHC projection $|\kappa_e|\lesssim 120$ \cite{dEnterria:2021xij}.

The new physics interpretation of this opportunity depends on whether a detectable deviation can survive other tests of the same dynamics.
This question was recently investigated in \cite{Erdelyi:2025axy,Allwicher:2025mmc}, which identified scenarios in which an enhanced electron Yukawa remains accessible to a Higgs-pole run despite complementary experimental constraints.
The available theory space is already restricted.
Scenarios in which this measurement provides the leading probe favor interactions aligned with the charged-lepton mass basis and preferentially coupled to electrons. Familiar flavor structures
do not single out the electron in this way.
Flavor anarchy is excluded due to charged lepton flavor violation, while the minimal implementations of frameworks such as Minimal Flavor Violation \cite{Chivukula:1987py, DAmbrosio:2002vsn}, $U(2)^5$ \cite{Barbieri:1995uv,Barbieri:1996ww,Barbieri:1997tu,Barbieri:2011ci,Barbieri:2012uh,Greljo:2022cah} or Minimal Flavor Protection \cite{Greljo:2025mwj, Greljo:2026kho} correlate modifications of the electron Yukawa with more tightly constrained heavier generations couplings.
Even for predominantly electrophilic interactions, the electron magnetic moment and electroweak precision measurements, particularly those projected at FCC-ee, can substantially restrict the deviations available to the Higgs-pole run.

There is, however, another irreducible aspect of large electron Yukawa
modifications, concerning how \emph{natural} it is to expect such
deviations from the perspective of an underlying UV dynamic.
Indeed, generating a contribution to the Higgs-electron coupling
that is not suppressed by the SM Yukawa generally requires
additional sources of electron chiral symmetry breaking.
A theory of flavor that accounts
for the small electron Yukawa can ordinarily rely on chiral symmetry
to preserve the hierarchy it generates: in the SM, setting the
electron Yukawa to zero restores this symmetry, so radiative
corrections to the electron mass are proportional to the mass itself.
In the presence of an independent source of chiral breaking, this no longer suffices to protect the electron mass.
The flavor theory must then
account for a small physical mass despite additive
corrections controlled by the scales and couplings of the new
dynamics that are required to obtain large Yukawa deviations. When these corrections exceed the observed mass, their
cancellation constitutes a \emph{fine-tuning} problem, analogous
to the familiar one for fundamental scalar masses.\footnote{Similar corrections to the muon mass arise in chirally enhanced models for the muon anomalous magnetic moment, see e.g.~\cite{Capdevilla:2020qel,Arkani-Hamed:2021xlp,Capdevilla:2021rwo,Greljo:2021npi, Paradisi:2022vqp}.}

For heavy new physics described by the SMEFT at dimension six, the origin of this cancellation is particularly transparent.
Focusing on the CP-even, chirally enhanced contribution, the Yukawa modification arises from
\begin{equation}
    \mathcal{L}\supset
    -y_e^{(0)}\,\bar{\ell}_L H e_R
    +C_{eH}(H^\dagger H)(\bar{\ell}_L H e_R)
    +\text{h.c.},
\end{equation}
where $y_e^{(0)}$ denotes the coupling of the renormalizable interaction.
After electroweak symmetry breaking, the electron mass and the physical Higgs--electron coupling read
\begin{gather}
    m_e =
    \frac{v}{\sqrt{2}}
    \left(
        y_e^{(0)}-\frac{v^2}{2}C_{eH}
    \right), \; 
    y_e =
    \frac{1}{\sqrt{2}}
    \left(
        y_e^{(0)}-\frac{3v^2}{2}C_{eH}
    \right), \nonumber \\
\kappa_e
    \equiv
    \frac{y_e}{m_e/v}
    =
    1-\frac{v^3}{\sqrt{2}m_e}C_{eH}.
\end{gather}
A large value of $|\kappa_e|$ therefore requires the dimension-four and dimension-six contributions to $m_e$ to cancel.
Treating $y_e^{(0)}$ and $C_{eH}$ as independent parameters at fixed $v$, this EFT tuning can be quantified through the Barbieri-Giudice (BG) measure \cite{Barbieri:1987fn},
\begin{align}
\begin{aligned}
    \Delta_e^{\rm EFT}
    =
    \max_i
    \left|
        \pdv{\log m_e}{\log p_i}
    \right|
    =
    \frac{1}{2}
    \max\left(
        |3-\kappa_e|,
        |1-\kappa_e|
    \right)
\end{aligned}
\label{eq:Deltae_TL}
\end{align}
with $p_i\in\{y_e^{(0)},C_{eH}\}$.
For $|\kappa_e|\gg1$, the required tuning grows linearly,
$\Delta_e^{\rm EFT}\simeq |\kappa_e|/2$ \cite{Allwicher:2025mmc}.

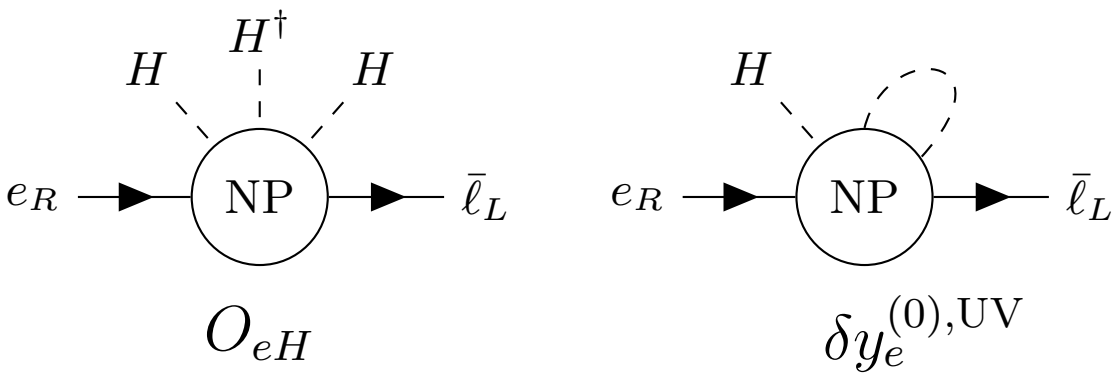
\begin{figure}[t]
\centering
\begin{tikzpicture}

\begin{scope}[xshift=0cm]
\begin{feynman}
    \vertex (l1) at (-1.5,0) {$e_R$};
    \vertex (r1) at (1.5,0) {$\bar \ell_L$};
    \vertex[draw, circle, fill=white, minimum size=0.9cm] (b1) at (0,0) { NP};

    \vertex (h1) at (-0.75,0.85) {$H$};
    \vertex (h2) at (0,1.1) {$H^\dagger$};
    \vertex (h3) at (0.75, 0.85) {$H$};

    \diagram*{
        (l1) -- [fermion] (b1) -- [fermion] (r1),
        (h1) -- [scalar] (b1),
        (h2) -- [scalar] (b1),
        (h3) -- [scalar] (b1),
    };
\end{feynman}
\node at (0,-0.9) {\large $O_{eH}$};
\end{scope}

\begin{scope}[xshift=4cm]
\begin{feynman}
\vertex (l2) at (-1.5,0) {$e_R$};
\vertex (r2) at (1.5,0) {$\bar \ell_L$};
\vertex[draw, circle, fill=white, minimum size=0.9cm] 
    (b2) at (0,0) { NP};

\vertex (h4) at (-0.75,0.85) {$H$};

\diagram*{
    (l2) -- [fermion] (b2) -- [fermion] (r2),
    (h4) -- [scalar] (b2),
};
\end{feynman}

\draw[dashed]
    (b2.north)
    .. controls (0.15,1.05) and (1.00,0.95) ..
    (b2.35);

\node at (0.4,-0.9) {\large $\delta y_e^{(0),\rm UV}$};
\end{scope}

\end{tikzpicture}
\caption{
$O_{eH}$ (left) and associated radiative
correction to the dimension-four electron Yukawa obtained by closing two Higgs legs into a loop (right).}
\label{fig:naturalness_cartoon}
\end{figure}

\Cref{eq:Deltae_TL}, however, captures only the cancellation visible in the low-energy EFT.
In a concrete UV completion, the chiral symmetry breaking responsible for $C_{eH}$ typically generates also additive corrections to the renormalizable electron Yukawa through threshold effects and running in the UV theory. These resolve the dynamics behind the effective operator and can introduce a sensitivity parametrically stronger than the EFT reference.
A representative contribution is illustrated in \cref{fig:naturalness_cartoon}.
At 1-loop, it is useful to parameterize it as
\begin{equation}
    \delta y_e^{(0),\rm UV}
    =
    -\frac{C_{eH}}{16\pi^2}\,
    \mathcal F(M_i,g_i/g_j),
\end{equation}
where $\mathcal F$ has mass dimension two and depends on UV masses $M_i$ and possibly on dimensionless ratios of couplings $g_i/g_j$.
It follows that
\begin{equation}
    \frac{\delta m_e^{\rm UV}}{m_e}
    =
    \frac{\kappa_e-1}{16\pi^2v^2}\,
    \mathcal F(M_i,g_i/g_j).
    \label{eq:generalUVtuning}
\end{equation}
For comparable mediator masses and couplings, dimensional analysis fixes
$\mathcal F\sim M_{\rm NP}^2$, leading to the estimate
\begin{equation}
    \Delta_e^{\rm UV}
    \sim
    |\kappa_e-1|
    \frac{M_{\rm NP}^2}{16\pi^2v^2}.
    \label{eq:NDA-tuning}
\end{equation}
This can be much more severe than the EFT tuning, particularly when experimental constraints force the new states to be heavy, $M_{\rm NP}\gtrsim 2~\mathrm{TeV}$~\cite{Allwicher:2025mmc}. The definitive size of this contribution depends on the mediator content and interactions, which determine both the mass dependence of $\mathcal F$ and the experimental bounds on the relevant masses.
Different UV completions can thus require parametrically different cancellations in the electron mass while generating the same low-energy coefficient $C_{eH}$, and as a result some might be regarded as more natural from a UV point of view.

The purpose of this work is to establish this UV dependence explicitly and ask,
\emph{how natural can new physics giving rise to a large electron Yukawa coupling be?} To answer this question, we first consider minimal renormalizable heavy new physics completions generating chirally enhanced contributions to $C_{eH}$, involving two vectorlike leptons, a vectorlike lepton and a charged scalar, or an additional Higgs doublet (\cref{sec:heavyNP}).
We determine the minimum tuning compatible with present and projected constraints, accounting also for the accompanying sensitivity of scalar masses.
These examples distinguish theories in which the UV corrections greatly exceed the EFT estimate from those that can remain close to that lower bound.

We then examine the assumptions underlying the dimension-six argument.
A scalar with a mass close to that of the Higgs cannot be treated with the same decoupling expansion and can reduce the electron mass cancellation required for a given Yukawa modification.
We illustrate this possibility with a light singlet coupled to a heavy vectorlike lepton (VLL), studying the phenomenology of this model in detail (\cref{sec:light_singlet}).

Finally, in \cref{sec:conclusions}, we also discuss two distinct roles of additional UV structure.
An approximately supersymmetric completion can suppress radiative sensitivity to heavy thresholds, while leaving the dimension-six mass cancellation intact.
Alternatively, collective flavor breaking can generate the electron mass predominantly through a higher-dimensional Yukawa operator, allowing an enhanced Higgs coupling without a cancellation between independent mass contributions.

\section{Fine-tuned heavy new physics}
\label{sec:heavyNP}

\subsection{Vectorlike leptons}
\label{sec:heavyVLL}

We first consider minimal models with two heavy VLLs capable of generating $O_{eH}$ at tree-level. The five possible
electroweak assignments denoted by L1-L5 in \cite{Erdelyi:2025axy} feature the schematic lagrangian
\begin{align}
\begin{split}
   & -  \mathcal L \supset 
    y_1\bar\ell_L H\Psi_{1,R}
    +\kappa_{12}\overline\Psi_{1,L}H^\dagger\Psi_{2,R}
    +y_2\overline\Psi_{2,L}H e_R
\\
    &+\bar\kappa_{12}\overline\Psi_{1,R}H^\dagger\Psi_{2,L}
    +M_1\overline\Psi_{1,L} \Psi_{1,R}
    +M_2\overline\Psi_{2,L}\Psi_{2,R}
    +\text{h.c.},
\end{split}
\label{eq:VLL_lagrangian}
\end{align}
with charges listed in \cref{tab:VLL} and explicit expressions collected in the Supplementary Material. We restrict the new interactions to
electrons and take all parameters real. Tree-level matching gives the
chirally enhanced contribution
\begin{equation}
        C_{eH}=c_{\rm VLL}\frac{y_1 \kappa_{12} y_2 }{M_1M_2},
    \label{eq:VLL_matching}
\end{equation}
with a representation-dependent coefficient $c_{\rm VLL}$. 

The additive 1-loop correction to the renormalizable electron
Yukawa can be read off from the same tree diagram by contracting
two of its three Higgs legs, as in \cref{fig:naturalness_cartoon}.
Consider first a contraction between the $\kappa_{12}$ vertex
and either of the two outer Yukawa vertices.
One VLL, say $\Psi_2$, then runs in a loop with the Higgs, inducing
a mass mixing $\mu_1 \bar \Psi_{1,L} e_R$ of order $\mu_1 \sim
y_2\kappa_{12}M_2^*/(16\pi^2)$ (\cref{fig:VLLdiag:a}).
This is possible whenever $\Psi_1$ has the quantum numbers of the
SM lepton.
Exchanging $\Psi_1$, equivalently rotating $e_R$ and
$\Psi_{1,R}$, gives
 $\delta y_e^{(0)}\sim y_1\mu_1/M_1$.
At fixed $C_{eH}$ this is proportional to $|M_2|^2$, and the
corresponding loop function in \cref{eq:generalUVtuning} reads,
up to a group factor,
\begin{equation}
    \mathcal F_{\rm leg}(M_2,\mu)
    \sim |M_2|^2\left(1+\log\frac{\mu^2}{|M_2|^2}\right)
    \label{eq:VLL_bubble}
\end{equation}
in $\overline{\rm MS}$. This gives quadratic sensitivity to one
VLL mass, provided the \emph{other} VLL can mix with a SM lepton.

The structure of this correction reflects the spurious symmetries of the
marginal interactions. For $\{y_e^{(0)},\bar\kappa_{12}\}\to0$
they respect two chiral $U(1)$'s, one acting on $\ell_L$ and
$\Psi_{1,R}$ and softly broken by $M_1$, the other on $e_R$ and
$\Psi_{2,L}$ and softly broken by $M_2$. The electron Yukawa is
charged under both, while the mixing $\mu_1$ only under the second,
with the same charge of $M_2^*$. The simultaneous presence of $M_1$ and $M_2$ allows the mixing to contribute then to $y_e^{(0)}$. 
This radiative correction is simply a manifestation of the instability of setting the mixing to zero at any scale.
Even if the flavor theory generates no mixing at some scale $\Lambda$, the
running encoded in the log dependence of \cref{eq:VLL_bubble} brings it back later. A field rotation can absorb
the mixing into $y_e^{(0)}$ at any given scale, as we do at the matching
one, turning its
running into additive running of the Yukawa, but the cancellation
is only moved from one parameter to the other.

The other possible contraction joins the two outer Yukawa vertices,
leaving the external Higgs at $\kappa_{12}$ (\cref{fig:VLLdiag:b}). Both VLLs now propagate
in the loop and the correction
is genuinely finite, with
\begin{equation}
    \mathcal F_{\rm vertex}(M_1,M_2)
    =\frac{|M_1|^2|M_2|^2}{|M_2|^2-|M_1|^2}
      \log\frac{|M_2|^2}{|M_1|^2}.
    \label{eq:VLL_triangle}
\end{equation}
Keeping either VLL light softens the vertex contribution, as
$ \mathcal F_{\rm vertex} \to M_{\rm light}^2\log(M_{\rm heavy}^2/M_{\rm light}^2)$ 
for hierarchical masses. A nonzero $\bar\kappa_{12}$ would enter a similar diagram, with no
soft mass insertions. Carrying the chiral charges of $y_e^{(0)}$, it is
naturally of the same size, and its correction to $y_e^{(0)}$ is
subleading. We thus set $\bar\kappa_{12}=0$ at the matching scale.

The electroweak representations determine which correction is present (\cref{tab:VLL}). In L1 both mass mixings are allowed, in L4 only one, and in either no vertex. In L3 only the vertex contributes.
L2 and L5 admit one mixing each and the vertex. For $M_1=M_2=\mu\equiv M$, $\mathcal{F}_{\rm tot} = 3M^2$ in all models, as anticipated in
\cref{eq:NDA-tuning}.

The small electron mass is not the only hierarchy
affected by these interactions. The VLLs obtain
their masses independently of electroweak symmetry
breaking, yet couple directly to the Higgs.
They therefore also transmit their heavy scale
to the Higgs mass, schematically
\begin{equation}
    \delta m_H^2
    \sim
    \frac{|y_1|^2|M_1|^2+|y_2|^2|M_2|^2
    +|\kappa_{12}|^2f(|M_1|^2,|M_2|^2)}{16\pi^2}.
    \label{eq:VLL_higgs_threshold}
\end{equation}
Even if the origin of the electroweak scale is
left unspecified, its stability against these
calculable thresholds is part of the naturalness
of the proposed completion \cite{Farina:2013mla}.
A hierarchy that reduces the electron
correction is of limited benefit if it requires
a larger cancellation in the Higgs mass.

Thus, to quantify the minimum tuning in each model required by the electron
and Higgs masses, we minimize their combined sensitivity
at fixed $\kappa_e$,
\begin{equation}
\begin{split}
    \Delta_{\min}(\kappa_e)
    =
    \min_{\boldsymbol p}\;&
    \max\{\Delta_e(\boldsymbol p),\Delta_H(\boldsymbol p)\},
    \\
    \text{subject to}\qquad&
    \kappa_e(\boldsymbol p)=\kappa_e,
    \qquad
    \Delta\chi^2(\boldsymbol p)\leq\Delta\chi^2_{95\%, n=5-1},
    \\
    &
    |y_1|,|y_2|,|\kappa_{12}|<\sqrt{4\pi},
    \qquad
    M_i>M_i^{\rm direct},
\end{split}
\label{eq:VLL_min_tuning}
\end{equation}
where $\boldsymbol p=(y_1,y_2,\kappa_{12},M_1,M_2)$
denotes the UV inputs at the matching scale.
Here $\Delta_e$ is evaluated at fixed $v$, while
$\Delta_H$ is the BG sensitivity of $m_H^2$, both evaluated at $\mu^2 = M_1 M_2$.
The minimization imposes the full FCC-ee likelihood employing the experimental uncertainties only scenario ``EXP'' of \cite{Greljo:2026ewo} including $Z,W$-pole and above-pole observables, plus forecasted HL-LHC direct searches mass bounds on VLL from \cite{Erdelyi:2025axy} and an approximate
perturbative unitarity bound on the Yukawa couplings \cite{Allwicher:2021rtd}. 
We use the full 1-loop matching obtained with \textsc{Matchete}~\cite{Fuentes-Martin:2022jrf} and restrict the scan to $1/10<M_1/M_2 <10$, as a larger hierarchy would require a two-step EFT matching.

\begin{figure}
    \centering
 \includegraphics[width=0.9\linewidth]{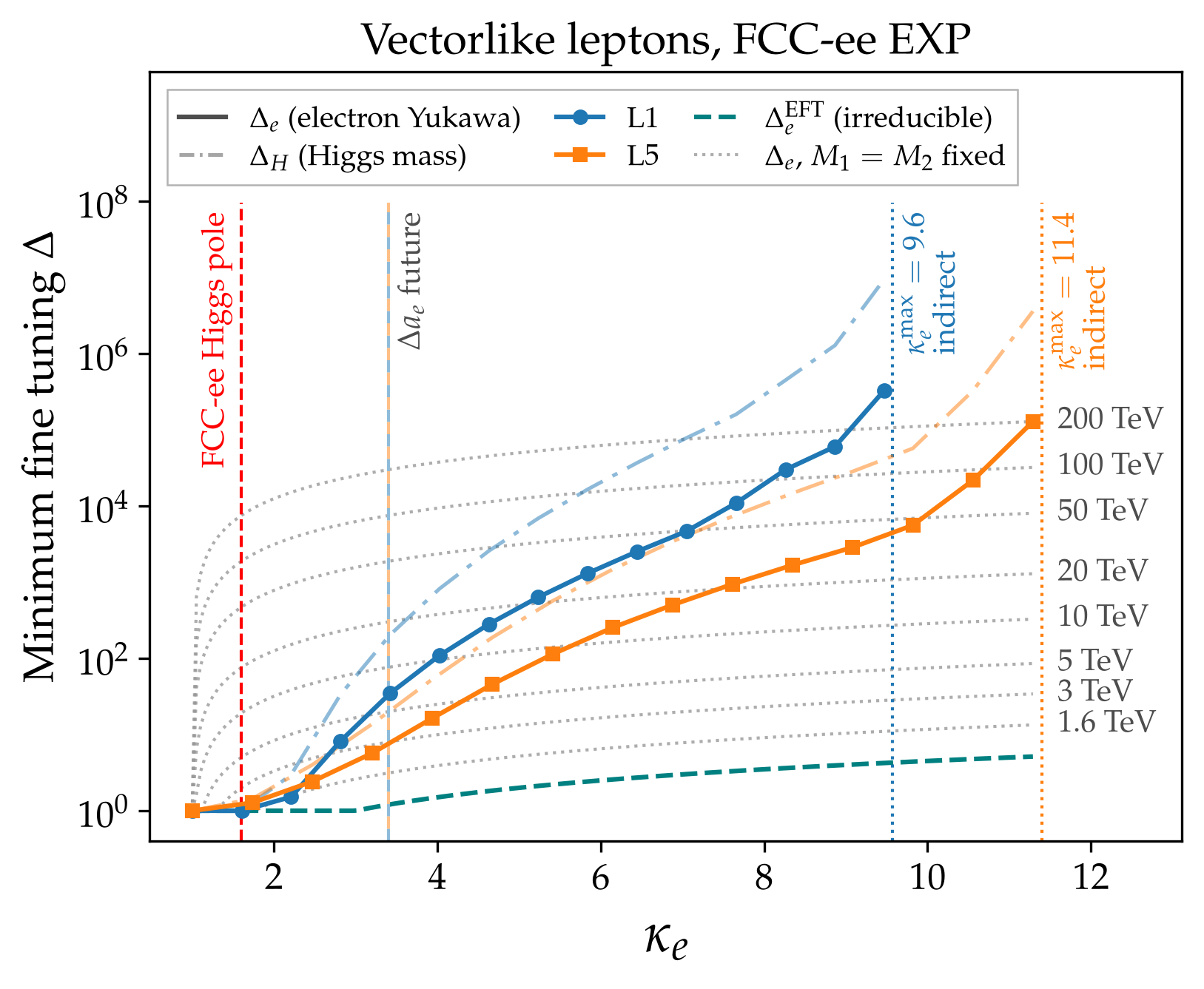}
    \caption{Minimum electron (solid) and Higgs (dash-dotted) mass tuning versus $\kappa_e$ allowed by FCC-ee indirect constraints for models L1 and L5. Gray dotted lines show electron mass tuning contours at fixed $M_1=M_2$, and the green dashed line the irreducible $O_{eH}$ EFT tuning. Vertical lines mark the future $\Delta a_e$, FCC-ee Higgs-pole and indirect FCC-ee reaches.
}
    \label{fig:VLLtuning}
\end{figure}

Figure~\ref{fig:VLLtuning} shows the minimum tunings at the joint point of \cref{eq:VLL_min_tuning} as a function of $\kappa_e$ for representative models L1 and L5, together
with the EFT reference \cref{eq:Deltae_TL}.
The difference between the two models reflects
their electron mass thresholds, with the Higgs
sensitivity limiting the improvement obtainable
from hierarchical VLL masses.
The FCC-ee indirect bounds easily explain why the overall
tuning can greatly exceed the EFT estimate.
Tree-level corrections to $Z$ currents
constrain $r_{1,2}=|y_{1,2}/M_{1,2}|$ via $Z\to e\bar e$.
Plugging FCC-ee sensitivities
$r_{1,2}\lesssim\mathcal O(10^{-2})\,\mathrm{TeV}^{-1}$ \cite{Gargalionis:2024jaw,Allwicher:2024sso,Greljo:2026kho}
and $|\kappa_{12}|\lesssim\sqrt{4\pi}$ in \cref{eq:VLL_matching}, this already
suggests $|\kappa_e| ^{\rm max}\sim \mathcal{O}(10)$. This is numerically confirmed, as we find $|\kappa_e| ^{\rm max} \simeq (9.6, 22.7, 11.0, 6.2, 11.4)$ in L1-L5.
Increasing the mediator masses cannot evade
this bound.
However, a large
$\kappa_{12}$ contributes to other precision observables at 1-loop, notably $\widehat T  \propto v^2 C_{HD}\sim v^2 |\kappa_{12}|^4/(16\pi^2M^2)$.
Suppressing this pushes the mediators
to higher masses and thus larger $|y_{1,2}|$, increasing the total tuning.

The electron magnetic dipole moment supplies an additional
constraint,
\begin{equation}
    \Delta a_e
    =
    -\eta\frac{m_e^2}{16\pi^2v^2}(\kappa_e-1),
    \qquad
    \eta=(1,5,5,9,1).
\end{equation}
At 1-loop the mass dependence is entirely
absorbed into $\kappa_e$. Using the latest measurement of $a_e$
\cite{Fan:2022eto} and the corresponding SM prediction
\cite{Czarnecki:1995sz,Giudice:2012ms,Nomura:2012sb,Aoyama:2012wj},
the present sensitivity already implies at 95\% CL $|\kappa_e|^{\rm max}
    \simeq 
    (25, 5.8, 5.8, 3.7, 25)$,
with future improvements in $(g-2)_e$
\cite{Giudice:2012ms, DiLuzio:2024sps}
probing values much closer to the SM.\footnote{We adopt the benchmark $|\Delta a_e|<6.6\times10^{-13}$ at 95\% CL
and assume a tenfold improvement in future sensitivity \cite{Erdelyi:2025axy},
pending resolution of the discrepancy between the Rb and Cs
determinations of $\alpha$.}
The smaller coefficients leave greater room for an enhancement in
L1 and L5, which we show in \cref{fig:VLLtuning}, leaving the other
representations to the Supplementary Material.

These models spectacularly illustrate the substantial naturalness
cost of an enhanced electron Yukawa, though its origin and magnitude depend on the mediator
representations and mass spectrum.
We next turn to scalar models, where
this dependence on the UV dynamics leads to
qualitatively different conclusions.

\subsection{Charged scalars}
\label{sec:heavyScalars}

Introducing a heavy scalar can soften the electron mass sensitivity,
but also changes the naturalness question. A scalar lighter than
the VLL can remove the quadratic dependence of the electron
threshold on the fermion mass. Whether this improves
the naturalness of the theory depends, however, on
what keeps the scalar light.

We consider first the minimal scalar and VLL completions SL3-SL6
of Ref.~\cite{Erdelyi:2025axy}. The scalar is a real $SU(2)_L$
triplet of hypercharge zero in SL3 and SL4, and a complex triplet
of hypercharge one in SL5 and SL6. The structure of the matching
is already apparent in SL3, where the VLL $F$ has the quantum
numbers of $\ell_L$. Assuming lepton number conservation, the
lagrangian contains
\begin{equation}
\begin{split}
    -\mathcal L &\supset  {}
    y_F\overline F_L H e_R
    +y_\Xi\Xi^I\bar\ell_L T^I F_R
    +\kappa_\Xi\Xi^I\overline F_L T^I F_R \\
    &+M_F\overline F_L F_R
    +\text{h.c.}
    +\frac{M_\Xi^2}{2}\,\Xi^I\Xi^I
    +\mu_\Xi\Xi^I H^\dagger T^I H
\end{split}
\label{eq:SL_lagrangian}
\end{equation}
Tree-level exchange of $F$ and $\Xi$ gives
\begin{equation}
    C_{eH}=-c_{\rm SL}
    \frac{y_F y_\Xi\mu_\Xi}{M_F M_\Xi^2},
    \label{eq:SL_matching}
\end{equation}
with $c_{\rm SL}$ in \cref{tab:SL} and the exact lagrangians in the Supplementary Material. We assume real couplings.

The symmetry structure mimics that of the two-VLL models. For
$\{y_e^{(0)},\kappa_\Xi\}\to0$ the Yukawa interactions preserve a
chiral $U(1)$, softly broken by $M_F$, and a $Z_2$ under which $\Xi$
and the SM lepton multiplet to which it couples are odd, softly
broken by $\mu_\Xi$. The electron Yukawa breaks both, so the additive
threshold requires $M_F$ and $\mu_\Xi$ together. The coupling
$\kappa_\Xi$, allowed in SL3 and SL4, plays the role of
$\bar\kappa_{12}$ above, and we
set it to zero at the matching scale, together with the mass mixing
$\overline F_R\ell_L$ that SL3 alone admits and that breaks only the
$Z_2$.
Unlike the two-VLL case, however, closing two Higgs legs in the
tree diagram for $C_{eH}$ yields only the finite vertex
contribution (\cref{fig:SLdiag:a}), since the triplet tadpole vanishes. This results in
$\mathcal F_{\rm SL}=3\mathcal F_{\rm vertex}$ in all four
models, with $\mathcal F_{\rm vertex}$ of
\cref{eq:VLL_triangle}. At fixed $\kappa_e$ and lighter
mediator mass, the electron threshold therefore grows only
logarithmically with the heavier mass.

The two possible hierarchies differ, however, in the stability of
the lighter mass. For $M_F\gg M_\Xi$, the same coupling $y_\Xi$
entering \cref{eq:SL_matching} gives
\begin{equation}
    \delta M_\Xi^2
    \sim \frac{|y_\Xi|^2}{16\pi^2}|M_F|^2 .
    \label{eq:SL_scalar_threshold}
\end{equation}
A mild electron threshold can then come at the price of a
cancellation in $M_\Xi^2$. For $M_\Xi\gg M_F$, chiral symmetry
protects the lighter fermion mass in the limit $\{y_e^{(0)},\kappa_\Xi\}\to0$.
Both hierarchies also induce Higgs mass corrections
$\delta m_H^2 \sim |y_F|^2 |M_F| ^2/(16\pi^2)$ and $\delta m_H^2 \sim  |\mu_\Xi|^2/(16\pi^2)$, together
with contributions from Higgs-triplet quartics. The trilinear
likewise contributes to the triplet mass.

To show the real tuning price of the model we therefore extend the minimization
in \cref{eq:VLL_min_tuning} to
$\max\{\Delta_e,\Delta_H,\Delta_\Xi\}$, where $\Delta_\Xi$ is the BG sensitivity of $M_\Xi^2$ to the UV parameters and $\mu^2 = M_F M_\Xi$. 
As for two-VLL models, the tree-level matching already strongly bounds the reach of a
Higgs-pole run. The trilinear breaks custodial symmetry
with $ \widehat T \propto v^2 |\mu_\Xi|^2/M_\Xi^4$, while
the VLL affects as usual $Z \to e \bar e$. With the FCC-ee projections and
$|y_\Xi|<\sqrt{4\pi}$, this already
limits $|\kappa_e| \lesssim \mathcal{O}(10)$. Approaching these requires a large
$|y_\Xi|$, which itself generates sizeable Higgs-lepton
and four-lepton operators at 1-loop that push both masses up and hence the tuning. $\Delta a_e$ also constrains $\kappa_e$, with a
dipole coefficient that now depends on the mass ratio.
At fixed $\kappa_e$, it vanishes for $M_F\gg M_\Xi$ in all
four models, while for equal masses $\eta=(-1,3,2,0)$, which leads to $|\kappa_e|^{\rm max}_{\rm degen.}\simeq (25, 9.1, 13)$ in SL3-SL5. Including the full expression in the numerical global minimization along with FCC-ee indirect constraints, we find $|\kappa_e|^{\rm max} \simeq (4.5, 19.4, 6.0, 10.6)$.

A special case is a single additional Higgs doublet coupled only to the electron. This allows a large $\kappa_e$ and a more direct separation between the Yukawa modification
and its radiative cost \cite{Allwicher:2025mmc}. The interactions are
\begin{equation}
    -\mathcal L\supset
    y_e^\Phi\bar\ell_L\Phi e_R
    +\big(\lambda_6 H^\dagger H+\lambda_7\Phi^\dagger\Phi\big)
    \Phi^\dagger H+\text{h.c.},
\end{equation}
where we take real couplings and diagonal masses at the matching scale.
Tree-level exchange of $\Phi$ gives
$C_{eH}=y_e^\Phi\lambda_6/M_\Phi^2$. As in the preceding
models, one may close two Higgs legs in the tree diagram to
obtain a correction to the renormalizable electron Yukawa.
Here, however, only the light doublet runs in the loop, and
the resulting contribution is reproduced in the EFT.

A heavy threshold arises from the independent quartic
$\lambda_7$ (\cref{fig:SLdiag:b}). Closing the two heavy fields at this vertex
renormalizes the $H$-$\Phi$ mass mixing by an amount proportional
to $\lambda_7 M_\Phi^2$. Through $y_e^\Phi$, this mixing induces
a correction to the electron Yukawa,
$\delta y_e^{\rm th}=3y_e^\Phi\lambda_7/(16\pi^2)$ at
$\mu=M_\Phi$. For a given Yukawa modification this amounts to
\begin{equation}
    \frac{\delta m_e^{\rm th}}{m_e}
    =-\frac{3(\kappa_e-1)}{16\pi^2}
      \frac{\lambda_7}{\lambda_6}\frac{M_\Phi^2}{v^2}.
    \label{eq:2HDM_matching}
\end{equation}
A small $\lambda_7$ can therefore suppress the heavy threshold
while leaving the tree-level enhancement intact. How small it
can naturally be follows from a $Z_2$ under which $\Phi$ and
$e_R$ are odd. The coupling $y_e^\Phi$ respects this symmetry,
while $y_e^{(0)}$, the doublet mass mixing and both quartics
break it. With $\lambda_6\neq0$, the mixed scalar quartics
generically regenerate $\lambda_7$ at 1-loop. Taking
$\lambda_7$ of this radiative size postpones the associated
electron-mass correction to 2-loop order.

Phenomenologically, Bhabha scattering constrains $y_e^\Phi/M_\Phi$ through tree-level four-electron interactions, while double Higgs
production probes $\lambda_6/M_\Phi$ through the shift in
the Higgs trilinear coupling. The chirally enhanced electron
dipole first arises at 2-loops in the minimal electrophilic
model \cite{Erdelyi:2025axy,Allwicher:2025mmc}. These constraints
leave room for sizeable Yukawa modifications with a doublet
near the TeV scale. The electron tuning can thus remain essentially
at the minimal EFT reference.

\begin{figure}[!htb]
    \centering    \includegraphics[width=0.9\linewidth]{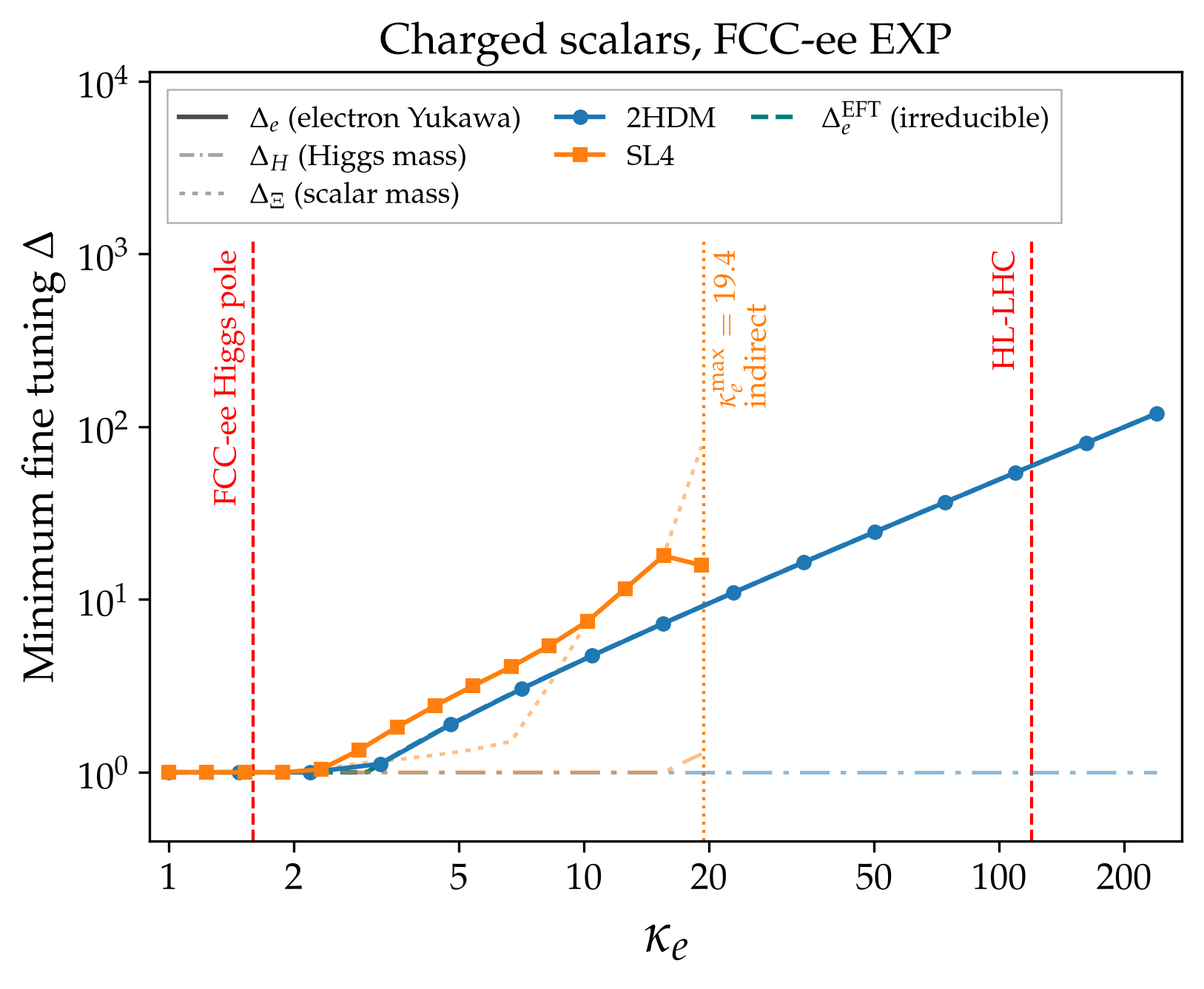}
    \caption{Minimum electron (solid) and Higgs or new scalar (dash-dotted, dashed) mass tuning versus $\kappa_e$ allowed by FCC-ee indirect constraints for the 2HDM and SL4. The green dashed line shows the irreducible $O_{eH}$ tuning, coinciding with the 2HDM curve. Vertical lines mark the HL-LHC, FCC-ee Higgs-pole and indirect reaches.
}
    \label{fig:scalar_tuning}
\end{figure}

We summarize in \cref{fig:scalar_tuning} the tuning required for a
given positive $\kappa_e-1$ in SL4 and in the electrophilic 2HDM.
Both can accommodate a given deviation with less tuning than
two-VLL models, in particular the electrophilic 2HDM.

\section{A light scalar singlet}
\label{sec:light_singlet}

In the heavy completions considered above, the coefficient of
$O_{eH}$ fixes both the modification of the Higgs coupling and
the irreducible contribution to the electron mass. A light scalar
that mixes with the Higgs changes this relation.

Consider a real singlet $S$ and a VLL $E$ with the
quantum numbers of $e_R$,\footnote{The case with quantum numbers of $\ell_L$ is qualitatively identical.} with real couplings and lagrangian \cite{Davoudiasl:2023huk, Erdelyi:2025axy}
\begin{align}
\begin{aligned}
    -\mathcal L &\supset {}
    y_E\bar\ell_L H E_R+y_S S\bar E_L e_R
    +M_E\bar E_L E_R+\text{h.c.}\\
    &+\tfrac{1}{2} m_S^2 S^2+\mu_{SH}S H^\dagger H - m_H^2|H|^2 + \tfrac{1}{2} \lambda_H|H|^4 .
\end{aligned}
\end{align}
For $M_E\gg m_S$, integrating out $E$ gives
$-\mathcal L_{\rm eff}\supset
(y_e^{(0)}+c_5 S)\bar\ell_L H e_R$, with
$c_5=- y_Ey_S /M_E$. Writing $H^0=(v+\hat h)/\sqrt{2}$ and $S=s_0+\hat s$, 
the scalar mass eigenstates are $h=c_\theta\hat h+s_\theta\hat s$
and $s=-s_\theta\hat h+c_\theta\hat s$. We then have
\begin{equation}
    m_e=\frac{v}{\sqrt{2}}\big(y_e^{(0)}+c_5s_0\big),
    \qquad
    \kappa_e=c_\theta+\frac{c_5v^2}{\sqrt{2}m_e}s_\theta .
    \label{eq:singlet_mass_yukawa}
\end{equation}
In the minimal potential above, the trilinear $\mu_{SH}$ induces both
the singlet vev, $s_0=-\mu_{SH}v^2/(2m_S^2)$, and the
mass mixing,
$\mu_{SH}v=(m_h^2-m_s^2)s_\theta c_\theta$, where $m_s$ is the
mass of the second eigenstate. At small mixing, the singlet
contribution to the electron mass is therefore
\begin{equation}
    \frac{\delta m_e^S}{m_e}
    = \frac{c_5s_0v}{\sqrt{2}m_e}
    \simeq \frac{\kappa_e-1}{2}
    \left(1-\frac{m_h^2}{m_s^2}\right).
    \label{eq:singlet_tree_tuning}
\end{equation}
For $m_s\gg m_h$ we recover the contribution inferred from $O_{eH}$.
As $m_s$ approaches $m_h$, a smaller $\mu_{SH}$ suffices to produce
the same mixing angle and the induced vev decreases accordingly, so
a fixed Higgs coupling requires less cancellation in $m_e$.  The gain is paid for by a coincidence in the scalar spectrum: the EFT tuning is effectively split into a cancellation in $m_e$
and a degeneracy of order $m_s^2/(m_s^2-m_h^2)$, each milder than the original.

The limit $y_e^{(0)}\to 0$ is the extreme case. As in the
scalar triplet models, the new Yukawa interactions then respect a
chiral $U(1)$ under which $E_L$ and $e_R$ rotate together, softly
broken by $M_E$, and a $Z_2$ under which $S$ and $e_R$ are odd,
softly broken by $\mu_{SH}$. The mass mixing $\bar E_L e_R$ breaks
only the $Z_2$ and we set it to zero as before.\footnote{The quartic $\lambda_{HS} S^2 H^\dagger H$ shifts the singlet mass by $\mathcal{O}(\lambda_{HS}v^2)$ and rescales \cref{eq:singlet_tree_tuning}. Taking it to be of loop size is technically natural and renders these effects negligible. Likewise, the coupling $y_{SE}S\bar{E}_L E_R$ plays the role of $\kappa_\Xi$ above. It is regenerated only at loop level via $\mu_{SH}$ or $y_e^{(0)}$, hence harmless.}
The electron mass needs both soft breakings. At tree-level they enter
through the induced vev, which supplies the entire mass, and the
scalar spectrum now predicts $\kappa_e$: setting $\delta m_e ^S/m_e = 1$ in
\cref{eq:singlet_tree_tuning}, one infers $\kappa_e\simeq 1+2/(1-m_h^2/m_s^2)$. The heavy
limit recovers $\kappa_e=3$, as for an electron mass
generated at dimension six. A large enhancement is then possible
without any tree-level cancellation in $m_e$, any departure from $\kappa_e=3$ being carried by the degeneracy of the scalar masses.

The additive 1-loop correction to $m_e$ requires the same two
breakings. Since the $y_E$ and $y_S$ vertices couple to the doublet
and the singlet, $h$ and $s$ enter the loop with
equal and opposite mixing factors. For $M_E\gg m_h,m_s$, the term
that would grow as $M_E^2$ at fixed $\kappa_e$ is common to both
scalar contributions and cancels. The surviving terms are then controlled
by the scalar masses and depend only logarithmically on $M_E$.
In the allowed region of our
scan, this correction remains below the tree-level one \cref{eq:singlet_tree_tuning}.

\begin{figure*}[!ht]
\centering
{\large Scalar singlet, HL-LHC + FCC-ee EXP, $M_E = 1$~TeV}\\[2ex]
\hfill
\raisebox{-0.0\height}{\includegraphics[width=0.44\textwidth]{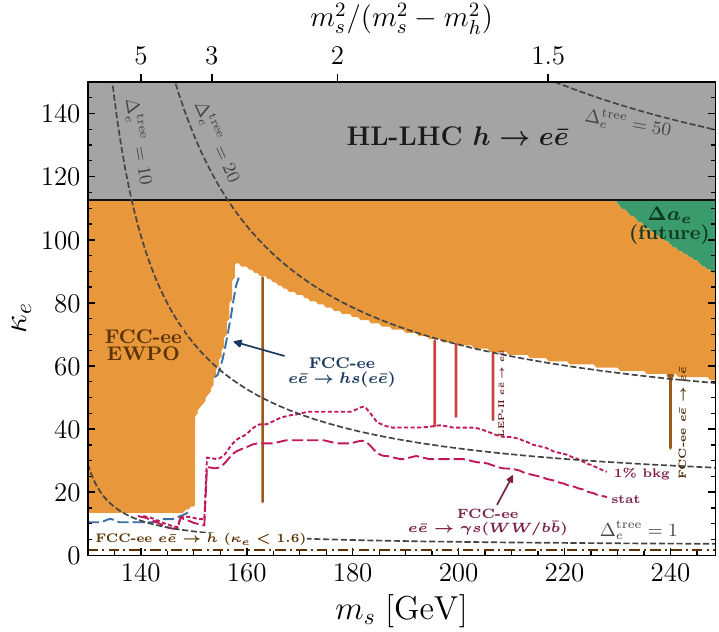}}
\hfill
\raisebox{-0.0\height}{\includegraphics[width=0.44\textwidth]{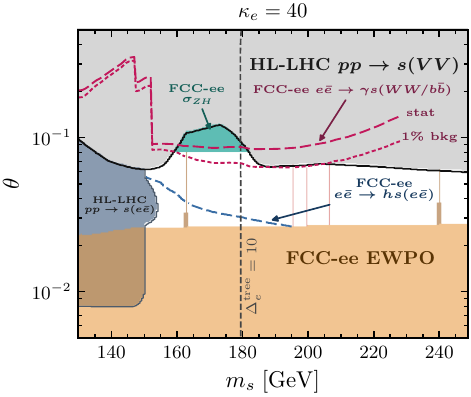}}
\hfill

        \caption{Projected constraints on the light singlet model for $M_E=1$~TeV and $\kappa_e>0$. Left: the white region admits at least
        one mixing angle consistent with all constraints. Shaded
        regions are labeled by the constraint excluding the last
        allowed mixing angle, in the order: HL-LHC searches, $\Delta a_e$,
        FCC-ee $\sigma_{ZH}$, FCC-ee EWPO, Bhabha scattering. Direct searches at FCC-ee are shown separately as colored dashed lines. Dashed gray contours show the tree-level electron mass tuning of \cref{eq:singlet_tree_tuning}. Right: individual
        constraints in the $(m_s,\theta)$ plane for $\kappa_e=40$.}
    \label{fig:singlet_future}
\end{figure*}

The VLL also corrects both scalar masses.
FCC-ee EWPOs require
$r_E\equiv |y_E/M_E|\lesssim 10^{-2}\,\mathrm{TeV}^{-1}$, that for a TeV scale VLL force small $|y_E|\lesssim 10^{-2}$
and with it the correction to the Higgs mass. The singlet
mass, however, receives a correction
$|\delta m_S^2|\simeq |y_S|^2|M_E|^2/(4\pi^2)$. This is potentially dangerous, since at fixed $\kappa_e$, reducing the
mixing requires a larger $|c_5|=r_E|y_S|$, and hence larger $|y_S|$.
For $M_E=1\,\mathrm{TeV}$ and $m_s>m_h$,  the EWPO constrain $|y_S|\lesssim 1.3$ (see below) implies $|\delta m_S^2|\lesssim \mathcal{O}(1)\times m_s^2$ and hence natural singlet masses in the allowed region.

The left panel of \cref{fig:singlet_future} shows the range of
$\kappa_e>0$ allowed at 95\% CL for each $m_s$, varying the mixing angle.\footnote{$\kappa_e<0$ is obtained replacing $\kappa_e-1\to-(|\kappa_e|+1)$.}
Our HL-LHC extrapolation of the direct $h\to e^+e^-$ searches
gives $\kappa_e\lesssim112$ throughout the mass range
\cite{CMS:2022urr, ATLAS:2019old}.
The electron magnetic moment
becomes visible only at large $m_s$: as in the electron mass correction, the $h$ and $s$ contributions cancel
for $m_s=m_h$, with the chirally enhanced 1-loop dipole giving
$\Delta a_e\propto-(\kappa_e-1)(m_s^2-m_h^2)/M_E^2$ for $m_{s,h}\ll M_E$.
2-loop Barr-Zee type diagrams add a term of opposite sign,
also $\propto(\kappa_e-1)$, which does not decouple with $M_E$ and is 2-5 times smaller in our benchmark.

The right panel shows the individual bounds that enter the left panel, illustrating their dependence on the mixing angle for $\kappa_e=40$.
At fixed $\kappa_e$, reducing $\theta$ increases both the singlet coupling to electrons, $g_{see}\simeq(m_e/v)(\kappa_e-1)/\theta$, and $|c_5|=r_E|y_S|\simeq\sqrt{2}m_e(\kappa_e-1)/(v^2\theta)$.
The increase in $g_{see}$ enhances the tree-level $s$ contribution to Bhabha scattering, which is observable in the data considered here only near the $s$ resonance \cite{ALEPH:2013dgf,Greljo:2024ytg}.
The coefficient $|c_5|$ is bounded by FCC-ee EWPO, where $r_E$ and $y_S$ enter separately and are profiled over.
The former shifts the $Z$ coupling to left-handed electrons at tree-level ($\propto v^2r_E^2$), while the latter shifts the coupling to right-handed electrons through a 1-loop $E$--$S$ diagram ($\propto v^2g'^2|y_S|^2/(16\pi^2M_E^2)$).
Another probe at small mixing is $e^+e^-\to hs$ at $365\,\mathrm{GeV}$.
The $hse\bar e$ contact interaction is proportional to $c_5$, so the production rate grows as the mixing decreases, while the larger $g_{see}$ makes the $s\to e^+e^-$ decay appreciable. We estimate the reach  using a dielectron resonance recoiling against the Higgs.
Radiative return $e^+e^-\to\gamma s$ at $\sqrt{s} \simeq 158, 163, 240$ and 365 GeV with $s \to W(\ell \nu) W(q\bar q')$ or $s \to b\bar b $ is likewise enhanced by $g_{see}$ and has larger reach. The dashed lines in \cref{fig:singlet_future} show the reach of the two searches for a background known exactly (stat) and to $1\%$.
We stress that both searches are our own estimates, meant to motivate dedicated studies. Details are in the Supplementary Material together with the other bounds.
At larger mixing, the doublet component of $s$ enhances $pp\to s\to ZZ$ at the HL-LHC \cite{ATLAS:2025eii}, while the inclusive $Zh$ rate at FCC-ee falls as $c_\theta^2$ \cite{Li:2025kjy}.

A range of mixing angles, albeit narrow, thus survives even for large Yukawa
departures from the SM, with the electron mass tuning
below the dimension-six estimate.

\section{Discussion and conclusions}
\label{sec:conclusions}

How much would an enhanced Higgs coupling to electrons tell us
about the origin of the electron mass?
Its mere presence would point to interactions unlike those predicted by conventional flavor models.
If their leading effect arises through $O_{eH}$, this operator also contributes $\sim (\kappa_e-1)/2$ times the observed $m_e$.
For $|\kappa_e|\gg1$, this already implies a cancellation.
From the perspective of a microscopic theory of flavor, however, the renormalizable Yukawa is itself a quantity to be explained, and includes the contribution of the heavy particles that generate a large $O_{eH}$. Their interactions break the electron chiral symmetry, and $m_e$ can receive additive corrections controlled by a heavy scale.
The electron mass then comes to resemble that of a fundamental scalar, and the cancellation
visible at dimension six can be only a fraction of the one required to account for the observed mass. 
Furthermore, the same particles necessarily interact
with the Higgs and hence also contribute to its mass. Whatever
the microscopic origin of the electroweak scale, both masses
must survive the calculable thresholds of the particles introduced
to modify the electron Yukawa, raising for both a finite
naturalness question \cite{Farina:2013mla}.

Precision measurements then gain a crucial role in determining how natural a Higgs-pole signal could be. In the two-VLL models, the
heavier the leptons must be to escape indirect detection, the
larger their Higgs couplings must be to maintain a given
enhancement. Near the indirect upper limit on $|\kappa_e|$ from FCC-ee
precision observables alone, the L1 model, for example, reaches a tuning of
nearly one part in $10^4$ in the electron mass, and even more in the Higgs mass. How much of
this cost is unavoidable depends on the mediator. In scalar-fermion models, a hierarchy
between a scalar triplet and a VLL can soften the electron threshold,
although keeping the triplet light can itself require a
cancellation. In the electrophilic 2HDM,
the quartic that enhances $\kappa_e$ is independent of the one
entering the leading electron threshold. A sizeable enhancement
can then remain close to the dimension-six tuning.

The connection with the Higgs mass suggests that the dynamics
protecting the electroweak scale could also reduce the radiative
cost in the electron mass. In a supersymmetric completion, the
mediators match onto the superpotential operator
$(H_uH_d) \ell H_d e^c $, and the dimension-four Yukawa is not renormalized.
The heavy threshold gets effectively replaced by a soft one,
$M_{\rm NP}^2\to m_{\rm SUSY}^2$, schematically obtained by contracting $H_u$
with $H_d$, where $m_{\rm SUSY}^2$ thus stands for $B\mu$ or $\mu$
times another soft mass. For $m_{\rm SUSY}\sim$ few TeV's the
radiative correction is comparable to the
dimension-six contribution, even if the mediators and their
partners are much heavier. However, low-scale
supersymmetry faces its own flavor challenges. Decoupling the scalars, as in split SUSY \cite{Arkani-Hamed:2004ymt, Giudice:2004tc}, typically removes the second Higgs doublet as well and restores the large threshold correction to the electron mass, and the Higgs mass still requires substantial tuning.
Flavor-blind soft terms, as in gauge mediation, suppress
additional flavor violation and can help accommodate a low
SUSY scale. Here they also suppress the electron-VLL superfield
mixing allowed by generic SUSY breaking. Nevertheless, gauge mediation presents well-known difficulties
\cite{Dvali:1996cu, Giudice:1998bp}, and the supersymmetric completion of the simplified models studied here
requires a reassessment of the phenomenological constraints.
Selectron loops, for
example, generate additional contributions to the electron
magnetic moment enhanced at large $\kappa_e$ and $\tan\beta$. Regardless, the tree-level cancellation
between the renormalizable Yukawa and $O_{eH}$ remains.

This last statement relies on the assumption that mediators are heavy enough for a single
operator ($O_{eH}$) to describe both the electron mass and coupling contribution. A light scalar singlet
near the Higgs mass changes
what $\kappa_e$ says about the mass in the first place. The
electron mass is related to the singlet vev, its Higgs coupling to the Higgs-singlet mixing. While for a heavy scalar both are governed by the same
inverse mass squared, a light scalar
produces the same mixing with a smaller induced vev, reducing the tree-level tuning.
The projected HL-LHC and FCC-ee constraints leave only a narrow range of mixing angles
at large $|\kappa_e|$, but within this range, the electron Yukawa can exceed
its SM value by tens of times with less cancellation than one would infer from $O_{eH}$.

The limit in which the singlet generates the entire electron
mass points to a further possibility. For $y_e^{(0)}=0$, taking
the singlet heavy gives $\kappa_e=3$ without any tree-level
cancellation, as $m_e$ arises from $O_{eH}$ alone.
More generally, higher powers of the Higgs field can themselves account
for the smallness of a fermion mass
\cite{Babu:1999me,Giudice:2008uua}. If the leading electron mass
operator is $(H^\dagger H)^{N}\bar\ell_L H e_R$, its dependence
on the vev fixes the coupling to one Higgs,
\begin{equation}
    m_e\propto g_* v \left(\frac{g_{*} v}{M_{*}}\right)^{2N},
    \qquad
    \kappa_e= \frac{\partial \log m_e}{\partial \log v}
    =2N+1 .
    \label{eq:collectiveBreaking}
\end{equation}
The question for the flavor theory is why the
operators with fewer Higgs fields are subleading. Recently, it was shown how collective flavor breaking can achieve this by means of
several Higgs insertions at tree-level \cite{Cohen:2025kwp}. Since in the UV theory closing a Higgs pair effectively replaces $(H\daga H) \to M_{*}^2/16\pi^2$, keeping
$|\kappa_e|\simeq2N+1$ favors mediators at or below a
few TeV's in this construction, which might be challenging given the current and projected constraints.

In conclusion, if naturalness is taken seriously as a plausibility criterion, the smallness of the electron mass may itself provide the strongest constraint on how large its Higgs coupling can be. Should HL-LHC and the earlier FCC-ee runs find no signs of the responsible dynamics, the simplest heavy new physics models could still accommodate an enhancement, but at the price of an increasingly delicate cancellation in the electron mass. As with the Higgs hierarchy problem, preserving naturalness would then come at some cost in simplicity, here in the structure needed to explain why the electron remains light in the presence of a large Higgs coupling. In these circumstances, the case for giving a dedicated Higgs-pole run high priority would rest less on the prospect of a large deviation and more on whether it can reach the coupling predicted by the SM.

\section*{Acknowledgments}

MP was supported by the Swiss National Science Foundation (SNSF) through grant TMSGI2-225951 until October 2026, and is currently supported by an SNSF postdoctoral Mobility fellowship (239322).
MP and AV thank the Mainz Institute for Theoretical Physics (MITP) of the DFG Cluster of Excellence PRISMA+ (Project ID 39083149) for its hospitality and support, as well as the organizers of the workshop ``Flavor for New Physics at Present and Future Colliders'', during which this project was conceived.
The authors also thank Admir Greljo,
Xavier Ponce D\'{\i}az and Andrea Sainaghi for useful comments on the manuscript.
The authors acknowledge the use of the artificial intelligence tools Claude (Anthropic) and Codex (OpenAI) to assist with language editing and numerical analyses, and take full responsibility for the content of the manuscript.

\newpage
\appendix 
\section{Representations and diagrams}

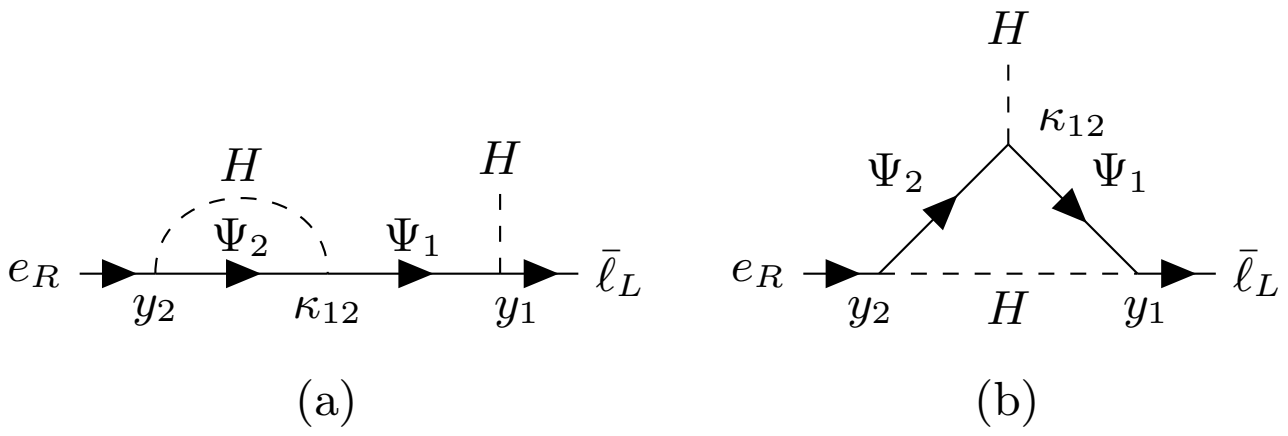
\begin{figure}[!ht]
\centering
\begin{subfigure}[b]{0.53\linewidth}
\centering
\begin{tikzpicture}[scale=0.57]
\begin{feynman}
\vertex (e)  at (-1.4,0) {$e_R$};
\vertex (v2) at (0,0);
\vertex (vk) at (2.0,0);
\vertex (v1) at (4.0,0);
\vertex (l)  at (5.4,0) {$\bar \ell_L$};
\vertex (h)  at (4.0,1.35) {$H$};
\diagram*{
(e) -- [fermion] (v2),
(v2) -- [fermion, edge label=$\Psi_2$] (vk),
(v2) -- [scalar, half left, edge label=$H$] (vk),
(vk) -- [fermion, edge label=$\Psi_1$] (v1),
(v1) -- [fermion] (l),
(v1) -- [scalar] (h),
};
\node at (0,-0.42) {$y_2$};
\node at (2.0,-0.42) {$\kappa_{12}$};
\node at (4.2,-0.45) {$y_1$};
\end{feynman}
\end{tikzpicture}
\caption{}\label{fig:VLLdiag:a}
\end{subfigure}\hfill
\begin{subfigure}[b]{0.46\linewidth}
\centering
\begin{tikzpicture}[scale=0.57]
\begin{feynman}
\vertex (e)  at (-1.4,0) {$e_R$};
\vertex (v2) at (0,0);
\vertex (vk) at (1.5,1.5);
\vertex (v1) at (3.0,0);
\vertex (l)  at (4.4,0) {$\bar \ell_L$};
\vertex (h)  at (1.5,2.85) {$H$};
\diagram*{
(e) -- [fermion] (v2),
(v2) -- [fermion, edge label=$\Psi_2$] (vk),
(vk) -- [fermion, edge label=$\Psi_1$] (v1),
(v1) -- [fermion] (l),
(v2) -- [scalar, edge label'=$H$] (v1),
(vk) -- [scalar] (h),
};
\node at (-0.1,-0.45) {$y_2$};
\node at (3.1,-0.45) {$y_1$};
\node at (2.25,1.75) {$\kappa_{12}$};
\end{feynman}
\end{tikzpicture}
\caption{}\label{fig:VLLdiag:b}
\end{subfigure}
\caption{1-loop corrections to $y_e^{(0)}$ in the two-VLL models.
(a) Self-energy with $\Psi_2$ in the loop, giving
$\mathcal F_{\rm leg}(M_2)$; exchanging the role of $\Psi_1$ and
$\Psi_2$ gives $\mathcal F_{\rm leg}(M_1)$. (b) Vertex correction
$\mathcal F_{\rm vertex}$.  Cutting the internal Higgs line gives the
tree-level diagram for $O_{eH}$.}
\label{fig:VLLdiag}
\end{figure}

\begin{table}[!ht]
\centering
\renewcommand{\arraystretch}{1.2}
\begin{tabular}{c c c c c c c}
\toprule
Model & $(\Psi_1,\Psi_2)$ & $c_{\rm VLL}$ & $n_1$ & $n_2$ & $n_{12}$ \\
\midrule
L1 & $(\mathbf 1_{-1},\mathbf 2_{-1/2})$ & $-1$ & $1$ & $2$ & -- \\
L2 & $(\mathbf 1_{-1},\mathbf 2_{-3/2})$ & $-1$ & -- & $2$ & $1$ \\
L3 & $(\mathbf 3_{-1},\mathbf 2_{-3/2})$ & $\tfrac14$ & -- & -- & $3$ \\
L4 & $(\mathbf 3_{-1},\mathbf 2_{-1/2})$ & $-\tfrac14$ & $3$ & -- & -- \\
L5 & $(\mathbf 3_{0},\mathbf 2_{-1/2})$ & $-\tfrac12$ & $\tfrac32$ & -- & $\tfrac32$ \\
\bottomrule
\end{tabular}
\caption{Two-VLL models. Representations under $SU(2)_L\times U(1)_Y$,
coefficient of \cref{eq:VLL_matching}, and weights in $\mathcal F=n_1\mathcal F_{\rm leg}(M_1)+n_2\mathcal F_{\rm leg}(M_2)
+n_{12}\mathcal F_{\rm vertex}$.}
\label{tab:VLL}
\end{table}

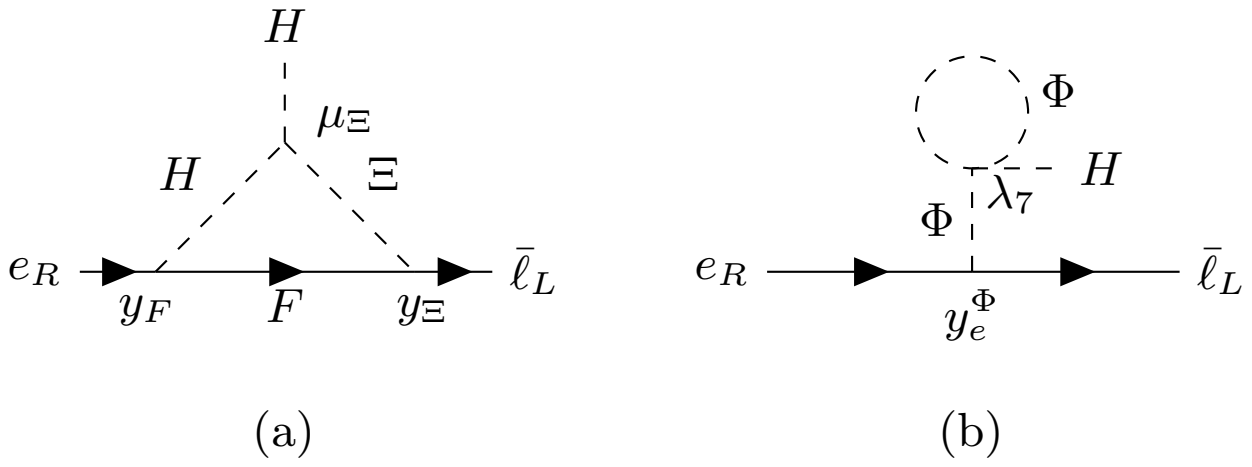
\begin{figure}[!ht]
\centering
\begin{subfigure}[b]{0.49\linewidth}
\centering
\begin{tikzpicture}[scale=0.57]
\begin{feynman}
\vertex (e)  at (-1.4,0) {$e_R$};
\vertex (vF) at (0,0);
\vertex (vk) at (1.5,1.5);
\vertex (vX) at (3.0,0);
\vertex (l)  at (4.4,0) {$\bar\ell_L$};
\vertex (h)  at (1.5,2.85) {$H$};
\diagram*{
(e) -- [fermion] (vF),
(vF) -- [fermion, edge label'=$F$] (vX),
(vX) -- [fermion] (l),
(vF) -- [scalar, edge label=$H$] (vk),
(vk) -- [scalar, edge label=$\Xi$] (vX),
(vk) -- [scalar] (h),
};
\node at (-0.1,-0.45) {$y_F$};
\node at (3.1,-0.45) {$y_\Xi$};
\node at (2.2,1.75) {$\mu_\Xi$};
\path (0,-1.2) -- (0,-1.2);
\end{feynman}
\end{tikzpicture}
\caption{}\label{fig:SLdiag:a}
\end{subfigure}\hfill
\begin{subfigure}[b]{0.49\linewidth}
\centering
\begin{tikzpicture}[scale=0.57]
\begin{feynman}
\vertex (e)  at (-1.4,0) {$e_R$};
\vertex (v)  at (1.5,0);
\vertex (q)  at (1.5,1.2);
\vertex (l)  at (4.4,0) {$\bar\ell_L$};
\vertex (h)  at (3.0,1.2) {$H$};
\diagram*{
(e) -- [fermion] (v),
(v) -- [fermion] (l),
(v) -- [scalar, edge label=$\Phi$] (q),
(q) -- [scalar] (h),
};
\draw[dashed] (1.5,1.85) circle (0.65);
\node at (2.5,2.1) {$\Phi$};
\node at (1.5,-0.5) {$y_e^\Phi$};
\node at (1.95,0.9) {$\lambda_7$};
\path (0,-1.2) -- (0,-1.2);
\end{feynman}
\end{tikzpicture}
\caption{}\label{fig:SLdiag:b}
\end{subfigure}
\caption{1-loop corrections to $y_e^{(0)}$ in the charged scalar
models. (a) Vertex correction, shown for SL3; cutting the internal Higgs
line gives the tree-level diagram for $O_{eH}$. (b) Threshold in the
electrophilic 2HDM.}
\label{fig:SLdiag}
\end{figure}

\begin{table}[!ht]
\centering
\renewcommand{\arraystretch}{1.2}
\begin{tabular}{c c c}
\toprule
Model & $(F,\Xi)$ & $c_{\rm SL}$\\
\midrule
SL3 & $(\mathbf 2_{-1/2},\mathbf 3_{0})$ & $\tfrac14$\\
SL4 & $(\mathbf 3_{-1},\mathbf 3_{0})$ & $\tfrac14$\\
SL5 & $(\mathbf 2_{-3/2},\mathbf 3_{1})$ & $\tfrac12$\\
SL6 & $(\mathbf 3_{0},\mathbf 3_{1})$ & $\tfrac12$\\
\bottomrule
\end{tabular}
\caption{Scalar-VLL models. Representations under
$SU(2)_L\times U(1)_Y$ and coefficient of \cref{eq:SL_matching}. In all
four models $\mathcal F_{\rm SL}=3\mathcal F_{\rm vertex}(M_F,M_\Xi)$.}
\label{tab:SL}
\end{table}

\newpage
\vspace*{\fill}
\bibliographystyle{JHEP}
\bibliography{bibliography.bib}

@article{dEnterria:2021xij,
    author = "d'Enterria, David and Poldaru, Andres and Wojcik, George",
    title = "{Measuring the electron Yukawa coupling via resonant s-channel Higgs production at FCC-ee}",
    eprint = "2107.02686",
    archivePrefix = "arXiv",
    primaryClass = "hep-ex",
    doi = "10.1140/epjp/s13360-021-02204-2",
    journal = "Eur. Phys. J. Plus",
    volume = "137",
    number = "2",
    pages = "201",
    year = "2022"
}

@article{Cohen:2025kwp,
    author = "Cohen, Timothy and McCullough, Matthew and Weiner, Neal",
    title = "{Powerful Yukawas}",
    eprint = "2512.04270",
    archivePrefix = "arXiv",
    primaryClass = "hep-ph",
    reportNumber = "CERN-TH-2025-227",
    month = "12",
    year = "2025"
}

@article{FCC:2025lpp,
    author = "Benedikt, M. and others",
    collaboration = "FCC",
    title = "{Future Circular Collider Feasibility Study Report: Volume 1, Physics, Experiments, Detectors}",
    eprint = "2505.00272",
    archivePrefix = "arXiv",
    primaryClass = "hep-ex",
    reportNumber = "CERN-FCC-PHYS-2025-0002",
    doi = "10.17181/CERN.9DKX.TDH9",
    month = "4",
    year = "2025"
}

@article{Davoudiasl:2023huk,
    author = "Davoudiasl, Hooman and Giardino, Pier Paolo",
    title = "{Electron g-2 foreshadowing discoveries at FCC-ee}",
    eprint = "2311.12112",
    archivePrefix = "arXiv",
    primaryClass = "hep-ph",
    doi = "10.1103/PhysRevD.109.075037",
    journal = "Phys. Rev. D",
    volume = "109",
    number = "7",
    pages = "075037",
    year = "2024"
}

@book{Altmann:2025feg,
    author = "Altmann, J. and others",
    title = "{ECFA Higgs, electroweak, and top Factory Study}",
    eprint = "2506.15390",
    archivePrefix = "arXiv",
    primaryClass = "hep-ex",
    reportNumber = "CERN-2025-005",
    doi = "10.23731/CYRM-2025-005",
    isbn = "978-92-9083-700-8, 978-92-9083-701-5",
    series = "CERN Yellow Reports: Monographs",
    volume = "5/2025",
    month = "6",
    year = "2025"
}

@article{Erdelyi:2025axy,
    author = {Erdelyi, Barbara Anna and Gr{\"o}ber, Ramona and Selimovic, Nudzeim},
    title = "{Probing new physics with the electron Yukawa coupling}",
    eprint = "2501.07628",
    archivePrefix = "arXiv",
    primaryClass = "hep-ph",
    doi = "10.1007/JHEP05(2025)135",
    journal = "JHEP",
    volume = "05",
    pages = "135",
    year = "2025"
}

@article{Allwicher:2025mmc,
    author = "Allwicher, Lukas and McCullough, Matthew and Renner, Sophie and Rocha, Duncan and Smith, Benjamin",
    title = "{The price of a large electron Yukawa modification}",
    eprint = "2511.02642",
    archivePrefix = "arXiv",
    primaryClass = "hep-ph",
    reportNumber = "CERN-TH-2025-201, DESY-25-142",
    doi = "10.1007/JHEP03(2026)201",
    journal = "JHEP",
    volume = "03",
    pages = "201",
    year = "2026"
}

@article{Arkani-Hamed:2021xlp,
    author = "Arkani-Hamed, Nima and Harigaya, Keisuke",
    title = "{Naturalness and the muon magnetic moment}",
    eprint = "2106.01373",
    archivePrefix = "arXiv",
    primaryClass = "hep-ph",
    doi = "10.1007/JHEP09(2021)025",
    journal = "JHEP",
    volume = "09",
    pages = "025",
    year = "2021"
}

@article{Capdevilla:2021rwo,
    author = "Capdevilla, Rodolfo and Curtin, David and Kahn, Yonatan and Krnjaic, Gordan",
    title = "{No-lose theorem for discovering the new physics of~$(g-2)_\mu$ at muon colliders}",
    eprint = "2101.10334",
    archivePrefix = "arXiv",
    primaryClass = "hep-ph",
    reportNumber = "FERMILAB-PUB-21-012-T",
    doi = "10.1103/PhysRevD.105.015028",
    journal = "Phys. Rev. D",
    volume = "105",
    number = "1",
    pages = "015028",
    year = "2022"
}

@article{Capdevilla:2020qel,
    author = "Capdevilla, Rodolfo and Curtin, David and Kahn, Yonatan and Krnjaic, Gordan",
    title = "{Discovering the physics of $(g-2)_\mu$ at future muon colliders}",
    eprint = "2006.16277",
    archivePrefix = "arXiv",
    primaryClass = "hep-ph",
    reportNumber = "FERMILAB-PUB-20-290-T",
    doi = "10.1103/PhysRevD.103.075028",
    journal = "Phys. Rev. D",
    volume = "103",
    number = "7",
    pages = "075028",
    year = "2021"
}

@article{Fuentes-Martin:2022jrf,
    author = {Fuentes-Mart{\'\i}n, Javier and K{\"o}nig, Matthias and Pag{\`e}s, Julie and Thomsen, Anders Eller and Wilsch, Felix},
    title = "{A proof of concept for matchete: an automated tool for matching effective theories}",
    eprint = "2212.04510",
    archivePrefix = "arXiv",
    primaryClass = "hep-ph",
    reportNumber = "MITP-22-105, TUM-HEP-1443/22, ZU-TH-58/22",
    doi = "10.1140/epjc/s10052-023-11726-1",
    journal = "Eur. Phys. J. C",
    volume = "83",
    number = "7",
    pages = "662",
    year = "2023"
}

@article{ALEPH:2013dgf,
    author = "Schael, S. and others",
    collaboration = "ALEPH, DELPHI, L3, OPAL, LEP Electroweak",
    title = "{Electroweak Measurements in Electron-Positron Collisions at W-Boson-Pair Energies at LEP}",
    eprint = "1302.3415",
    archivePrefix = "arXiv",
    primaryClass = "hep-ex",
    reportNumber = "CERN-PH-EP-2013-022",
    doi = "10.1016/j.physrep.2013.07.004",
    journal = "Phys. Rept.",
    volume = "532",
    pages = "119--244",
    year = "2013"
}

@article{Fan:2022eto,
    author = "Fan, X. and Myers, T. G. and Sukra, B. A. D. and Gabrielse, G.",
    title = "{Measurement of the Electron Magnetic Moment}",
    eprint = "2209.13084",
    archivePrefix = "arXiv",
    primaryClass = "physics.atom-ph",
    doi = "10.1103/PhysRevLett.130.071801",
    journal = "Phys. Rev. Lett.",
    volume = "130",
    number = "7",
    pages = "071801",
    year = "2023"
}

@article{Czarnecki:1995sz,
    author = "Czarnecki, Andrzej and Krause, Bernd and Marciano, William J.",
    title = "{Electroweak corrections to the muon anomalous magnetic moment}",
    eprint = "hep-ph/9512369",
    archivePrefix = "arXiv",
    reportNumber = "TTP-95-34, TTP95-34",
    doi = "10.1103/PhysRevLett.76.3267",
    journal = "Phys. Rev. Lett.",
    volume = "76",
    pages = "3267--3270",
    year = "1996"
}

@article{Giudice:2012ms,
    author = "Giudice, G. F. and Paradisi, P. and Passera, M.",
    title = "{Testing new physics with the electron g-2}",
    eprint = "1208.6583",
    archivePrefix = "arXiv",
    primaryClass = "hep-ph",
    reportNumber = "CERN-PH-TH-2012-017-a",
    doi = "10.1007/JHEP11(2012)113",
    journal = "JHEP",
    volume = "11",
    pages = "113",
    year = "2012"
}

@article{Nomura:2012sb,
    author = "Nomura, Daisuke and Teubner, Thomas",
    title = "{Hadronic contributions to the anomalous magnetic moment of the electron and the hyperfine splitting of muonium}",
    eprint = "1208.4194",
    archivePrefix = "arXiv",
    primaryClass = "hep-ph",
    reportNumber = "LTH-954, TU-916",
    doi = "10.1016/j.nuclphysb.2012.10.001",
    journal = "Nucl. Phys. B",
    volume = "867",
    pages = "236--243",
    year = "2013"
}

@article{Aoyama:2012wj,
    author = "Aoyama, Tatsumi and Hayakawa, Masashi and Kinoshita, Toichiro and Nio, Makiko",
    title = "{Tenth-Order QED Contribution to the Electron g-2 and an Improved Value of the Fine Structure Constant}",
    eprint = "1205.5368",
    archivePrefix = "arXiv",
    primaryClass = "hep-ph",
    reportNumber = "RIKEN-QHP-25",
    doi = "10.1103/PhysRevLett.109.111807",
    journal = "Phys. Rev. Lett.",
    volume = "109",
    pages = "111807",
    year = "2012"
}

@article{DiLuzio:2024sps,
    author = "Di Luzio, Luca and Keshavarzi, Alexander and Masiero, Antonio and Paradisi, Paride",
    title = "{Model-Independent Tests of the Hadronic Vacuum Polarization Contribution to the Muon g-2}",
    eprint = "2408.01123",
    archivePrefix = "arXiv",
    primaryClass = "hep-ph",
    doi = "10.1103/PhysRevLett.134.011902",
    journal = "Phys. Rev. Lett.",
    volume = "134",
    number = "1",
    pages = "011902",
    year = "2025"
}

@article{Barbieri:1987fn,
    author = "Barbieri, Riccardo and Giudice, G. F.",
    title = "{Upper Bounds on Supersymmetric Particle Masses}",
    reportNumber = "CERN-TH-4825/87",
    doi = "10.1016/0550-3213(88)90171-X",
    journal = "Nucl. Phys. B",
    volume = "306",
    pages = "63--76",
    year = "1988"
}

@article{Greljo:2024ytg,
    author = "Greljo, Admir and Tiblom, Hector and Valenti, Alessandro",
    title = "{New physics through flavor tagging at FCC-ee}",
    eprint = "2411.02485",
    archivePrefix = "arXiv",
    primaryClass = "hep-ph",
    doi = "10.21468/SciPostPhys.18.5.152",
    journal = "SciPost Phys.",
    volume = "18",
    number = "5",
    pages = "152",
    year = "2025"
}

@article{CMS:2026xbb,
    author = "Hayrapetyan, Aram and others",
    collaboration = "CMS",
    title = "{Search for a new heavy scalar resonance decaying to a pair of Z bosons in the four-lepton final state in proton-proton collisions at $\sqrt{s}$ = 13 TeV}",
    eprint = "2605.26462",
    archivePrefix = "arXiv",
    primaryClass = "hep-ex",
    reportNumber = "CMS-HIG-24-002, CERN-EP-2026-116",
    month = "5",
    year = "2026"
}

@article{CMS:2024ulc,
    author = "Tumasyan, Armen and others",
    collaboration = "CMS",
    title = "{Search for a scalar or pseudoscalar dilepton resonance produced in association with a massive vector boson or top quark-antiquark pair in multilepton events at s=13{\,}{\,}TeV}",
    eprint = "2402.11098",
    archivePrefix = "arXiv",
    primaryClass = "hep-ex",
    reportNumber = "CMS-EXO-21-018, CERN-EP-2023-304",
    doi = "10.1103/PhysRevD.110.012013",
    journal = "Phys. Rev. D",
    volume = "110",
    number = "1",
    pages = "012013",
    year = "2024"
}

@article{ATLAS:2022vkf,
    author = "Aad, Georges and others",
    collaboration = "ATLAS",
    title = "{A detailed map of Higgs boson interactions by the ATLAS experiment ten years after the discovery}",
    eprint = "2207.00092",
    archivePrefix = "arXiv",
    primaryClass = "hep-ex",
    reportNumber = "CERN-EP-2022-057",
    doi = "10.1038/s41586-022-04893-w",
    journal = "Nature",
    volume = "607",
    number = "7917",
    pages = "52--59",
    year = "2022",
    note = "[Erratum: Nature 612, E24 (2022)]"
}

@article{CMS:2026zxu,
    author = "Hayrapetyan, Aram and others",
    collaboration = "CMS",
    title = "{Combined measurements and interpretations of Higgs boson production and decay in proton{\textendash}proton collisions at $\sqrt{s} = 13\,\textrm{TeV}$}",
    eprint = "2602.18611",
    archivePrefix = "arXiv",
    primaryClass = "hep-ex",
    reportNumber = "CMS-HIG-21-018, CERN-EP-2026-009",
    doi = "10.1088/1361-6633/ae72c4",
    journal = "Rept. Prog. Phys.",
    volume = "89",
    number = "8",
    pages = "087801",
    year = "2026"
}

@article{CMS:2021ctt,
    author = "Sirunyan, Albert M and others",
    collaboration = "CMS",
    title = "{Search for resonant and nonresonant new phenomena in high-mass dilepton final states at $ \sqrt{s} $ = 13 TeV}",
    eprint = "2103.02708",
    archivePrefix = "arXiv",
    primaryClass = "hep-ex",
    reportNumber = "CMS-EXO-19-019, CERN-EP-2021-026",
    doi = "10.1007/JHEP07(2021)208",
    journal = "JHEP",
    volume = "07",
    pages = "208",
    year = "2021"
}

@article{CMS:2022urr,
    author = "Tumasyan, Armen and others",
    collaboration = "CMS",
    title = "{Search for the Higgs boson decay to a pair of electrons in proton-proton collisions at s=13TeV}",
    eprint = "2208.00265",
    archivePrefix = "arXiv",
    primaryClass = "hep-ex",
    reportNumber = "CMS-HIG-21-015, CERN-EP-2022-131",
    doi = "10.1016/j.physletb.2023.137783",
    journal = "Phys. Lett. B",
    volume = "846",
    pages = "137783",
    year = "2023"
}

@book{LHCHiggsCrossSectionWorkingGroup:2016ypw,
    author = "de Florian, D. and others",
    collaboration = "LHC Higgs Cross Section Working Group",
    title = "{Handbook of LHC Higgs Cross Sections: 4. Deciphering the Nature of the Higgs Sector}",
    eprint = "1610.07922",
    archivePrefix = "arXiv",
    primaryClass = "hep-ph",
    reportNumber = "CERN-2017-002-M, CERN-2017-002",
    doi = "10.23731/CYRM-2017-002",
    series = "CERN Yellow Reports: Monographs",
    volume = "2",
    year = "2017"
}

@article{ATLAS:2020tlo,
    author = "Aad, Georges and others",
    collaboration = "ATLAS",
    title = "{Search for heavy resonances decaying into a pair of Z bosons in the $\ell ^+\ell ^-\ell '^+\ell '^-$ and $\ell ^+\ell ^-\nu {{\bar{\nu }}}$ final states using 139 $\mathrm {fb}^{-1}$ of proton{\textendash}proton collisions at $\sqrt{s} = 13\,$TeV with the ATLAS detector}",
    eprint = "2009.14791",
    archivePrefix = "arXiv",
    primaryClass = "hep-ex",
    reportNumber = "CERN-EP-2020-153",
    doi = "10.1140/epjc/s10052-021-09013-y",
    journal = "Eur. Phys. J. C",
    volume = "81",
    number = "4",
    pages = "332",
    year = "2021"
}

@article{ATLAS:2017uhp,
    author = "Aaboud, Morad and others",
    collaboration = "ATLAS",
    title = "{Search for heavy resonances decaying into $WW$ in the $e\nu\mu\nu$ final state in $pp$ collisions at $\sqrt{s}=13$ TeV with the ATLAS detector}",
    eprint = "1710.01123",
    archivePrefix = "arXiv",
    primaryClass = "hep-ex",
    reportNumber = "CERN-EP-2017-214",
    doi = "10.1140/epjc/s10052-017-5491-4",
    journal = "Eur. Phys. J. C",
    volume = "78",
    number = "1",
    pages = "24",
    year = "2018"
}

@article{ATLAS:2025eii,
    author = "Aad, Georges and others",
    collaboration = "ATLAS, CMS",
    title = "{Highlights of the HL-LHC physics projections by ATLAS and CMS}",
    eprint = "2504.00672",
    archivePrefix = "arXiv",
    primaryClass = "hep-ex",
    reportNumber = "ATL-PHYS-PUB-2025-018, CMS-HIG-25-002",
    month = "4",
    year = "2025"
}

@article{Alwall:2014hca,
    author = "Alwall, J. and Frederix, R. and Frixione, S. and Hirschi, V. and Maltoni, F. and Mattelaer, O. and Shao, H. -S. and Stelzer, T. and Torrielli, P. and Zaro, M.",
    title = "{The automated computation of tree-level and next-to-leading order differential cross sections, and their matching to parton shower simulations}",
    eprint = "1405.0301",
    archivePrefix = "arXiv",
    primaryClass = "hep-ph",
    reportNumber = "CERN-PH-TH-2014-064, CP3-14-18, LPN14-066, MCNET-14-09, ZU-TH-14-14",
    doi = "10.1007/JHEP07(2014)079",
    journal = "JHEP",
    volume = "07",
    pages = "079",
    year = "2014"
}

@article{Li:2025kjy,
    author = "Li, Ang and Eysermans, Jan and Bernardi, Gregorio and Dewyspelaere, Kevin and Selvaggi, Michele and Paus, Christoph",
    title = "{Model-independent ZH production cross section at FCC-ee}",
    eprint = "2512.21290",
    archivePrefix = "arXiv",
    primaryClass = "hep-ex",
    month = "12",
    year = "2025"
}

@article{Wang:2020lkq,
    author = "Wang, Yan and Berggren, Mikael and List, Jenny",
    title = "{ILD Benchmark: Search for Extra Scalars Produced in Association with a $Z$ boson at $\sqrt{s}=500$ GeV}",
    eprint = "2005.06265",
    archivePrefix = "arXiv",
    primaryClass = "hep-ex",
    reportNumber = "Report-no: ILD-PHYS-PUB-2019-011",
    month = "5",
    year = "2020"
}

@article{Giappichini:2026vlg,
    author = "Giappichini, Sofia and Klute, Markus and Presilla, Matteo and Zuo, Xunwu and Cepeda, Maria",
    title = "{Projections of H$\rightarrow \tau \tau $ cross-section at FCC-ee}",
    eprint = "2601.11383",
    archivePrefix = "arXiv",
    primaryClass = "hep-ph",
    doi = "10.1140/epjc/s10052-026-16238-2",
    journal = "Eur. Phys. J. C",
    volume = "86",
    number = "8",
    pages = "1016",
    year = "2026"
}

@article{Desai:2026bix,
    author = "Desai, Aman and Robens, Tania",
    title = "{Search for Invisibly Decaying Light Scalars at the FCC-ee}",
    eprint = "2606.16284",
    archivePrefix = "arXiv",
    primaryClass = "hep-ph",
    reportNumber = "RBI-ThPhys-2026-19",
    month = "6",
    year = "2026"
}

@article{Barger:2007im,
    author = "Barger, Vernon and Langacker, Paul and McCaskey, Mathew and Ramsey-Musolf, Michael J. and Shaughnessy, Gabe",
    title = "{LHC Phenomenology of an Extended Standard Model with a Real Scalar Singlet}",
    eprint = "0706.4311",
    archivePrefix = "arXiv",
    primaryClass = "hep-ph",
    reportNumber = "MAD-PH-07-1492",
    doi = "10.1103/PhysRevD.77.035005",
    journal = "Phys. Rev. D",
    volume = "77",
    pages = "035005",
    year = "2008"
}

@article{Chivukula:1987py,
    author = "Chivukula, R. Sekhar and Georgi, Howard",
    title = "{Composite Technicolor Standard Model}",
    reportNumber = "BUHEP-87-2, HUTP-87/A003",
    doi = "10.1016/0370-2693(87)90713-1",
    journal = "Phys. Lett. B",
    volume = "188",
    pages = "99--104",
    year = "1987"
}

@article{DAmbrosio:2002vsn,
    author = "D'Ambrosio, G. and Giudice, G. F. and Isidori, G. and Strumia, A.",
    title = "{Minimal flavor violation: An Effective field theory approach}",
    eprint = "hep-ph/0207036",
    archivePrefix = "arXiv",
    reportNumber = "CERN-TH-2002-147, IFUP-TH-2002-17",
    doi = "10.1016/S0550-3213(02)00836-2",
    journal = "Nucl. Phys. B",
    volume = "645",
    pages = "155--187",
    year = "2002"
}

@article{Barbieri:2011ci,
    author = "Barbieri, Riccardo and Isidori, Gino and Jones-Perez, Joel and Lodone, Paolo and Straub, David M.",
    title = "{$U(2)$ and Minimal Flavour Violation in Supersymmetry}",
    eprint = "1105.2296",
    archivePrefix = "arXiv",
    primaryClass = "hep-ph",
    doi = "10.1140/epjc/s10052-011-1725-z",
    journal = "Eur. Phys. J. C",
    volume = "71",
    pages = "1725",
    year = "2011"
}

@article{Barbieri:1995uv,
    author = "Barbieri, Riccardo and Dvali, G. R. and Hall, Lawrence J.",
    title = "{Predictions from a U(2) flavor symmetry in supersymmetric theories}",
    eprint = "hep-ph/9512388",
    archivePrefix = "arXiv",
    reportNumber = "LBL-38065, UCB-PTH-95-44",
    doi = "10.1016/0370-2693(96)00318-8",
    journal = "Phys. Lett. B",
    volume = "377",
    pages = "76--82",
    year = "1996"
    }

@article{Barbieri:1996ww,
    author = "Barbieri, Riccardo and Hall, Lawrence J. and Raby, Stuart and Romanino, Andrea",
    title = "{Unified theories with U(2) flavor symmetry}",
    eprint = "hep-ph/9610449",
    archivePrefix = "arXiv",
    reportNumber = "IFUP-TH-61-96, LBL-39488, OHSTPY-HEP-T-96-033, UCB-PTH-96-45",
    doi = "10.1016/S0550-3213(97)00134-X",
    journal = "Nucl. Phys. B",
    volume = "493",
    pages = "3--26",
    year = "1997"
}

@article{Barbieri:1997tu,
    author = "Barbieri, Riccardo and Hall, Lawrence J. and Romanino, Andrea",
    title = "{Consequences of a U(2) flavor symmetry}",
    eprint = "hep-ph/9702315",
    archivePrefix = "arXiv",
    reportNumber = "IFUP-TH-4-97, LBL-39946, LBNL-39946, UCB-PTH-97-06",
    doi = "10.1016/S0370-2693(97)00372-9",
    journal = "Phys. Lett. B",
    volume = "401",
    pages = "47--53",
    year = "1997"
}

@article{Barbieri:2012uh,
    author = "Barbieri, Riccardo and Buttazzo, Dario and Sala, Filippo and Straub, David M.",
    title = "{Flavour physics from an approximate $U(2)^3$ symmetry}",
    eprint = "1203.4218",
    archivePrefix = "arXiv",
    primaryClass = "hep-ph",
    doi = "10.1007/JHEP07(2012)181",
    journal = "JHEP",
    volume = "07",
    pages = "181",
    year = "2012"
}

@article{Greljo:2022cah,
    author = "Greljo, Admir and Palavri{\'c}, Ajdin and Thomsen, Anders Eller",
    title = "{Adding Flavor to the SMEFT}",
    eprint = "2203.09561",
    archivePrefix = "arXiv",
    primaryClass = "hep-ph",
    doi = "10.1007/JHEP10(2022)005",
    journal = "JHEP",
    volume = "10",
    pages = "010",
    year = "2022"
}

@article{Farina:2013mla,
    author = "Farina, Marco and Pappadopulo, Duccio and Strumia, Alessandro",
    title = "{A modified naturalness principle and its experimental tests}",
    eprint = "1303.7244",
    archivePrefix = "arXiv",
    primaryClass = "hep-ph",
    doi = "10.1007/JHEP08(2013)022",
    journal = "JHEP",
    volume = "08",
    pages = "022",
    year = "2013"
}

@article{CMS:2022bcb,
    collaboration = "CMS",
    title = "{Search for high mass resonances decaying into $\mathrm{W^+}\mathrm{W^-}$ in the dileptonic final state with $138\,\text{fb}^{-1}$ of proton-proton collisions at $\sqrt{s}=13\,\text{TeV}$}",
    reportNumber = "CMS-PAS-HIG-20-016",
    year = "2022"
}

@article{ATLAS:2019old,
    author        = "Aad, Georges and others",
    collaboration = "ATLAS",
    title         = "{Search for the Higgs boson decays $H \to ee$ and $H \to e\mu$ in $pp$ collisions at $\sqrt{s} = 13$ TeV with the ATLAS detector}",
    eprint        = "1909.10235",
    archivePrefix = "arXiv",
    primaryClass  = "hep-ex",
    doi           = "10.1016/j.physletb.2019.135148",
    journal       = "Phys. Lett. B",
    volume        = "801",
    pages         = "135148",
    year          = "2020"
}

@article{Falkowski:2015krw,
    author = "Falkowski, Adam and Mimouni, Kin",
    title = "{Model independent constraints on four-lepton operators}",
    eprint = "1511.07434",
    archivePrefix = "arXiv",
    primaryClass = "hep-ph",
    doi = "10.1007/JHEP02(2016)086",
    journal = "JHEP",
    volume = "02",
    pages = "086",
    year = "2016"
}

@article{Babu:1999me,
    author = "Babu, K. S. and Nandi, S.",
    title = "{Natural fermion mass hierarchy and new signals for the Higgs boson}",
    eprint = "hep-ph/9907213",
    archivePrefix = "arXiv",
    reportNumber = "OSU-HEP-99-07",
    doi = "10.1103/PhysRevD.62.033002",
    journal = "Phys. Rev. D",
    volume = "62",
    pages = "033002",
    year = "2000"
}

@article{Giudice:2008uua,
    author = "Giudice, Gian F. and Lebedev, Oleg",
    title = "{Higgs-dependent Yukawa couplings}",
    eprint = "0804.1753",
    archivePrefix = "arXiv",
    primaryClass = "hep-ph",
    reportNumber = "CERN-PH-TH-2008-069",
    doi = "10.1016/j.physletb.2008.05.062",
    journal = "Phys. Lett. B",
    volume = "665",
    pages = "79--85",
    year = "2008"
}

@article{Grimus:2008nb,
    author = "Grimus, W. and Lavoura, L. and Ogreid, O. M. and Osland, P.",
    title = "{The Oblique parameters in multi-Higgs-doublet models}",
    eprint = "0802.4353",
    archivePrefix = "arXiv",
    primaryClass = "hep-ph",
    reportNumber = "UWTHPH-2008-4",
    doi = "10.1016/j.nuclphysb.2008.04.019",
    journal = "Nucl. Phys. B",
    volume = "801",
    pages = "81--96",
    year = "2008"
}

@article{Arkani-Hamed:2004ymt,
    author = "Arkani-Hamed, Nima and Dimopoulos, Savas",
    title = "{Supersymmetric unification without low energy supersymmetry and signatures for fine-tuning at the LHC}",
    eprint = "hep-th/0405159",
    archivePrefix = "arXiv",
    doi = "10.1088/1126-6708/2005/06/073",
    journal = "JHEP",
    volume = "06",
    pages = "073",
    year = "2005"
}

@article{Giudice:2004tc,
    author = "Giudice, G. F. and Romanino, A.",
    title = "{Split supersymmetry}",
    eprint = "hep-ph/0406088",
    archivePrefix = "arXiv",
    reportNumber = "CERN-PH-TH-2004-100",
    doi = "10.1016/j.nuclphysb.2004.08.001",
    journal = "Nucl. Phys. B",
    volume = "699",
    pages = "65--89",
    year = "2004",
    note = "[Erratum: Nucl.Phys.B 706, 487--487 (2005)]"
}

@article{Dvali:1996cu,
    author = "Dvali, G. R. and Giudice, G. F. and Pomarol, A.",
    title = "{The Mu problem in theories with gauge mediated supersymmetry breaking}",
    eprint = "hep-ph/9603238",
    archivePrefix = "arXiv",
    reportNumber = "CERN-TH-96-61",
    doi = "10.1016/0550-3213(96)00404-X",
    journal = "Nucl. Phys. B",
    volume = "478",
    pages = "31--45",
    year = "1996"
}

@article{Giudice:1998bp,
    author = "Giudice, G. F. and Rattazzi, R.",
    title = "{Theories with gauge mediated supersymmetry breaking}",
    eprint = "hep-ph/9801271",
    archivePrefix = "arXiv",
    reportNumber = "CERN-TH-97-380",
    doi = "10.1016/S0370-1573(99)00042-3",
    journal = "Phys. Rept.",
    volume = "322",
    pages = "419--499",
    year = "1999"
}

@article{Cherchiglia:2016eui,
    author = {Cherchiglia, Adriano and Kneschke, Patrick and St{\"o}ckinger, Dominik and St{\"o}ckinger-Kim, Hyejung},
    title = "{The muon magnetic moment in the 2HDM: complete two-loop result}",
    eprint = "1607.06292",
    archivePrefix = "arXiv",
    primaryClass = "hep-ph",
    doi = "10.1007/JHEP10(2021)242",
    journal = "JHEP",
    volume = "01",
    pages = "007",
    year = "2017",
    note = "[Erratum: JHEP 10, 242 (2021)]"
}

@article{Greljo:2026ewo,
    author = "Greljo, Admir and Maura, Victor and Stefanek, Ben A. and Valenti, Alessandro",
    title = "{New Physics in Disguise: Standard Model Parameters at a Tera-$Z$ Factory}",
    eprint = "2612.04481",
    archivePrefix = "arXiv",
    primaryClass = "hep-ph",
    month = "12",
    year = "2026"
}

@article{Greljo:2026kho,
    author = {Greljo, Admir and Ponce D{\'\i}az, Xavier and Sch{\"o}newei{\ss}, Lia},
    title = "{Flavour Chains at the TeV Edge}",
    eprint = "2611.05464",
    archivePrefix = "arXiv",
    primaryClass = "hep-ph",
    month = "11",
    year = "2026"
}

@article{Allwicher:2024sso,
    author = "Allwicher, Lukas and McCullough, Matthew and Renner, Sophie",
    title = "{New physics at Tera-Z: precision renormalised}",
    eprint = "2408.03992",
    archivePrefix = "arXiv",
    primaryClass = "hep-ph",
    reportNumber = "CERN-TH-2024-133, ZU-TH 39/24",
    doi = "10.1007/JHEP02(2025)164",
    journal = "JHEP",
    volume = "02",
    pages = "164",
    year = "2025"
}

@article{Gargalionis:2024jaw,
    author = "Gargalionis, John and Quevillon, Jeremie and Vuong, Pham Ngoc Hoa and You, Tevong",
    title = "{Linear Standard Model extensions in the SMEFT at one loop and Tera-Z}",
    eprint = "2412.01759",
    archivePrefix = "arXiv",
    primaryClass = "hep-ph",
    reportNumber = "DESY-24-184, ADP-24-19/T1258, KCL-PH-TH-2024-72, DESY-24-184; ADP-24-19/T1258; KCL-PH-TH-2024-72;",
    doi = "10.1007/JHEP07(2025)136",
    journal = "JHEP",
    volume = "07",
    pages = "136",
    year = "2025"
}

@article{Greljo:2025mwj,
    author = "Greljo, Admir and Palavri{\'c}, Ajdin and Stefanek, Ben A.",
    title = "{Minimal Flavor Protection for TeV-scale New Physics}",
    eprint = "2512.04159",
    archivePrefix = "arXiv",
    primaryClass = "hep-ph",
    month = "12",
    year = "2025"
}

@article{Greljo:2021npi,
    author = "Greljo, Admir and Soreq, Yotam and Stangl, Peter and Thomsen, Anders Eller and Zupan, Jure",
    title = "{Muonic force behind flavor anomalies}",
    eprint = "2107.07518",
    archivePrefix = "arXiv",
    primaryClass = "hep-ph",
    doi = "10.1007/JHEP04(2022)151",
    journal = "JHEP",
    volume = "04",
    pages = "151",
    year = "2022"
}

@article{Paradisi:2022vqp,
    author = "Paradisi, Paride and Sumensari, Olcyr and Valenti, Alessandro",
    title = "{High-energy frontier of the muon g-2 at a muon collider}",
    eprint = "2203.06103",
    archivePrefix = "arXiv",
    primaryClass = "hep-ph",
    doi = "10.1103/PhysRevD.106.115038",
    journal = "Phys. Rev. D",
    volume = "106",
    number = "11",
    pages = "115038",
    year = "2022"
}

@article{Herrmann:2026exd,
    author = "Herrmann, Lena and Aumiller, Sara and Mimasu, Ken and Portal{\`e}s, Louis and Selvaggi, Michele",
    title = "{Probing the Effective HZ$\gamma$ Coupling via H$\gamma$ Production at FCC-ee}",
    eprint = "2609.21104",
    archivePrefix = "arXiv",
    primaryClass = "hep-ph",
    month = "9",
    year = "2026"
}

@article{Allwicher:2021rtd,
    author = "Allwicher, Lukas and Arnan, Pere and Barducci, Daniele and Nardecchia, Marco",
    title = "{Perturbative unitarity constraints on generic Yukawa interactions}",
    eprint = "2108.00013",
    archivePrefix = "arXiv",
    primaryClass = "hep-ph",
    doi = "10.1007/JHEP10(2021)129",
    journal = "JHEP",
    volume = "10",
    pages = "129",
    year = "2021"
}


\clearpage
\onecolumngrid
\setcounter{page}{1}

\setcounter{section}{0}
\setcounter{subsection}{0}
\setcounter{equation}{0}
\setcounter{figure}{0}
\setcounter{table}{0}

\counterwithout{equation}{section}

\renewcommand{\thesection}{\Roman{section}}
\renewcommand{\thesubsection}{\thesection.\alph{subsection}}
\renewcommand{\theequation}{S\arabic{equation}}
\renewcommand{\thefigure}{S\arabic{figure}}
\renewcommand{\thetable}{S\arabic{table}}
\startsupplementarytoc

\begin{center}
{\large\bfseries
Supplementary Material for ``The unbearable lightness of the electron''}

\vspace{0.5em}

Lukas Born, Marko Pesut, Alessandro Valenti
\end{center}

{
\hypersetup{linkcolor=black, urlcolor=black}
\supplementarytableofcontents
}

\vspace{1em}

\section{Heavy new physics}

\subsection{Two vectorlike leptons}
\label{supp:twoVLL}

The lagrangians for models L1-L5 read
\begin{equation}
\begin{aligned}
-\mathcal L_{\rm L1} \supset {}&
y_1\,\bar\ell_L H\Psi_{1,R}
+\kappa_{12}\,\overline{\Psi_{1,L}}H^\dagger\Psi_{2,R}
+y_2\,\overline{\Psi_{2,L}}H e_R
+\bar\kappa_{12}\,\overline{\Psi_{1,R}}H^\dagger\Psi_{2,L}
+M_1\,\overline{\Psi_{1,L}}\Psi_{1,R}
+M_2\,\overline{\Psi_{2,L}}\Psi_{2,R}
+\mathrm{h.c.},
\\[1mm]
-\mathcal L_{\rm L2} \supset {} &
y_1\,\bar\ell_L H\Psi_{1,R}
+\kappa_{12}\,\overline{\Psi_{1,L}}\widetilde H^\dagger\Psi_{2,R}
+y_2\,\overline{\Psi_{2,L}}\widetilde H e_R
+\bar\kappa_{12}\,\overline{\Psi_{1,R}}
\widetilde H^\dagger\Psi_{2,L}
+M_1\,\overline{\Psi_{1,L}}\Psi_{1,R}
+M_2\,\overline{\Psi_{2,L}}\Psi_{2,R}
+\mathrm{h.c.},
\\[1mm]
-\mathcal L_{\rm L3} \supset {}&
y_1\,\bar\ell_L T^I H\Psi_{1,R}^I
+\kappa_{12}\,\overline{\Psi_{1,L}^I}
\widetilde H^\dagger T^I\Psi_{2,R}
+y_2\,\overline{\Psi_{2,L}}\widetilde H e_R
+\bar\kappa_{12}\,\overline{\Psi_{1,R}^I}
\widetilde H^\dagger T^I\Psi_{2,L}
+M_1\,\overline{\Psi_{1,L}^I}\Psi_{1,R}^I
+M_2\,\overline{\Psi_{2,L}}\Psi_{2,R}
+\mathrm{h.c.},
\\[1mm]
-\mathcal L_{\rm L4} \supset {}&
y_1\,\bar\ell_L T^I H\Psi_{1,R}^I
+\kappa_{12}\,\overline{\Psi_{1,L}^I}
H^\dagger T^I\Psi_{2,R}
+y_2\,\overline{\Psi_{2,L}}H e_R
+\bar\kappa_{12}\,\overline{\Psi_{1,R}^I}
H^\dagger T^I\Psi_{2,L}
+M_1\,\overline{\Psi_{1,L}^I}\Psi_{1,R}^I
+M_2\,\overline{\Psi_{2,L}}\Psi_{2,R}
+\mathrm{h.c.},
\\[1mm]
-\mathcal L_{\rm L5} \supset {}&
y_1\,\bar\ell_L T^I\widetilde H\Psi_{1,R}^I
+\kappa_{12}\,\overline{\Psi_{1,L}^I}
\widetilde H^\dagger T^I\Psi_{2,R}
+y_2\,\overline{\Psi_{2,L}}H e_R
+\bar\kappa_{12}\,\overline{\Psi_{1,R}^I}
\widetilde H^\dagger T^I\Psi_{2,L}
+M_1\,\overline{\Psi_{1,L}^I}\Psi_{1,R}^I
+M_2\,\overline{\Psi_{2,L}}\Psi_{2,R}
+\mathrm{h.c.},
\end{aligned}
\label{eq:VLLexplicit}
\end{equation}
where $T^I=\sigma^I/2$ and $\widetilde H=i\sigma^2H^*$.
The coupling $\bar\kappa_{12}$ is independent of $\kappa_{12}$. We set it to zero at the matching scale, as in the main text.
In L5 we take the hypercharge-zero triplet $\Psi_1$ to be
Dirac and conserve lepton number.
With a Majorana triplet, the $y_1$ interaction would instead
generate the Weinberg operator at tree-level, requiring either
a high mass scale or a strongly suppressed $y_1$ in the absence
of an additional protection mechanism.

In \cref{tab:VLLloopfunctions} we collect the explicit VLL representations, $c_{\rm VLL}$ of \cref{eq:VLL_matching} and 1-loop threshold correction to the renormalizable Yukawa $y_e ^{(0)}$ and to the Higgs mass parameter in the $\overline{\rm MS}$ scheme, with $-\mathcal{L}_{\rm SM} \supset -m_H^2 |H|^2 + \lambda_H |H|^4/2$.
The expressions have been cross-checked with \textsc{Matchete} \cite{Fuentes-Martin:2022jrf}. Representative diagrams for $y_e^{(0)}$ are the ones of \cref{fig:VLLdiag}: self-energy corrections to an external leg correspond to the effective mass mixing between the SM lepton and the VLL to which it connects, as mentioned in the main text. The triangle diagram corresponds to the vertex correction and is sensitive only to the lightest mass in the loop. This can be seen explicitly from the basic integrals entering the two corrections, 
\begin{align}
\mathcal B(M)
&\equiv
\left[
\mu^{2\epsilon}
\int\frac{d^d k}{(2\pi)^d}
\frac{M}{k^2(k^2-M^2)}
\right]_{\overline{\rm MS}}
=
\frac{iM}{16\pi^2}
\left(1+\log\frac{\mu^2}{M^2}\right) \qquad (\text{self-energy}),
\label{eq:bubble-integral}
\\[2mm]
\mathcal T(M_1,M_2)
&\equiv
\mu^{2\epsilon}
\int\frac{d^d k}{(2\pi)^d}
\frac{M_1M_2}
{k^2(k^2-M_1^2)(k^2-M_2^2)}
=
\frac{-i}{16\pi^2}
\frac{M_1M_2}{M_2^2-M_1^2}
\log\frac{M_2^2}{M_1^2} \qquad (\text{vertex}).
\label{eq:triangle-integral}
\end{align}

\begin{table}[!ht]
\centering
\renewcommand{\arraystretch}{2}
\begin{tabular}{c|c|c|l|l}
\toprule
Model & $(\Psi_1,\Psi_2)$ & $c_{\rm VLL}$
& $\mathcal F(M_1,M_2;\mu)$
& $16\pi^2\,\delta m_H^2$ \\
\midrule

L1 &
$\left(\bm{1}_{-1},\bm{2}_{-1/2}\right)$ &
$-1$ &
$M_1^2 L_1+2M_2^2 L_2$ &
$-2|y_1|^2M_1^2L_1-2|y_2|^2M_2^2L_2-2|\kappa_{12}|^2\mathcal G$
\\

L2 &
$\left(\bm{1}_{-1},\bm{2}_{-3/2}\right)$ &
$-1$ &
$
2 M_2^2L_2
+\frac{M_1^2 M_2^2}{M_2^2-M_1^2}
\log\frac{M_2^2}{M_1^2}
$ &
$-2|y_1|^2M_1^2L_1-2|y_2|^2M_2^2L_2-2|\kappa_{12}|^2\mathcal G$
\\

L3 &
$\left(\bm{3}_{-1},\bm{2}_{-3/2}\right)$ &
$\frac{1}{4}$ &
$\frac{3M_1^2M_2^2}{M_2^2-M_1^2}
\log\frac{M_2^2}{M_1^2}$ &
$-\frac32|y_1|^2M_1^2L_1-2|y_2|^2M_2^2L_2-\frac32|\kappa_{12}|^2\mathcal G$
\\

L4 &
$\left(\bm{3}_{-1},\bm{2}_{-1/2}\right)$ &
$-\frac{1}{4}$ &
$3M_1^2 L_1$ &
$-\frac32|y_1|^2M_1^2L_1-2|y_2|^2M_2^2L_2-\frac32|\kappa_{12}|^2\mathcal G$
\\

L5 &
$\left(\bm{3}_{0},\bm{2}_{-1/2}\right)$ &
$-\frac{1}{2}$ &
$
\frac{3M_1^2}{2} L_1
+ \frac{3}{2}\frac{ M_1^2 M_2^2}{M_2^2-M_1^2}
\log\frac{M_2^2}{M_1^2}
$ &
$-\frac32|y_1|^2M_1^2L_1-2|y_2|^2M_2^2L_2-\frac32|\kappa_{12}|^2\mathcal G$
\\

\bottomrule
\end{tabular}
\caption{
L1-L5 vectorlike lepton representations under
$SU(2)_L\times U(1)_Y$, tree-level matching coefficients
$c_{\rm VLL}$ defined in \cref{eq:VLL_matching}, loop
functions entering \cref{eq:generalUVtuning}, and 1-loop
corrections to the Higgs mass parameter in $\overline{\rm MS}$
at zero external momentum, with
$L_i=1+\log(\mu^2/M_i^2)$,
$\mathcal G=M_1^2L_1+M_2^2L_2
-\frac{M_1^2M_2^2}{M_2^2-M_1^2}\log\frac{M_2^2}{M_1^2}$
and $\mu$ the matching scale.
For $M_1=M_2=\mu=M$, all loop functions reduce to
$\mathcal F=3M^2$ and $\mathcal G=M^2$.
}
\label{tab:VLLloopfunctions}
\end{table}

In particular, for the self-energy contributions, the renormalized mixings are
$\mu_1\overline{\Psi_{1,L}}e_R+\mathrm{h.c.}$ in L1 and L2,
and $\mu_2\bar\ell_L\Psi_{2,R}+\mathrm{h.c.}$ in L1, L4
and L5. Neither mixing is allowed in L3. Their 1-loop
counterterms contain additive contributions proportional to
$\kappa_{12}y_2M_2 ^*$ and $y_1\kappa_{12}M_1^*$, respectively,
with representation-dependent group factors. These
contributions remain nonzero for
$y_e^{(0)}=\bar\kappa_{12}=0$.
There are two equivalent ways to describe this
renormalization. In a fixed field basis, the mass mixings
run and contribute to the electron Yukawa when the heavy
fermions are integrated out. Alternatively, scale-dependent
field rotations can keep the mixings zero at every scale,
transferring their running into the Yukawa beta functions.
Consequently, the absence of an additive term in the
fixed basis beta function of $y_e^{(0)}$ does not imply
protection of the electron mass. The single heavy mass
insertion in each mixing counterterm produces the quadratic
mass dependence of the corresponding self-energy contribution
at fixed $C_{eH}$.
In our analysis, the renormalized mass mixings and
$\bar\kappa_{12}$ vanish at the matching scale. The
logarithms in \cref{tab:VLLloopfunctions} encode the scale
dependence associated with mixing renormalization. Boundary
conditions imposed at a higher scale $\Lambda$ would
require consistent evolution to the mediator scale and
would introduce additional logarithms of $\Lambda/M_i$.

The Higgs mass corrections come from a single topology, the fermion
bubble on the Higgs line at zero external momentum. For
$\bar\kappa_{12}=0$ no mass insertion contributes, and the only
integral needed is
\begin{equation}
\mathcal{A}(M_1,M_2)\equiv\left[\mu^{2\epsilon}\!\int\!\frac{d^dk}{(2\pi)^d}\,
\frac{k^2}{(k^2-M_1^2)(k^2-M_2^2)}\right]_{\overline{\rm MS}}
=\frac{i}{16\pi^2}\,\frac{M_1^4L_1-M_2^4L_2}{M_1^2-M_2^2}, \qquad L_i = 1 + \log \frac{\mu^2}{M_i^2}.
\label{eq:higgsBubble}
\end{equation}
The loop with both VLLs gives $\mathcal G=-16\pi^2 i\,\mathcal A(M_1,M_2)$,
while a loop with one VLL and one SM lepton corresponds to
$\mathcal A(M_i,0)$ and gives $M_i^2L_i$.

\begin{figure}[!htb]
    \centering
    \raisebox{-0.5\height}{%
    \includegraphics[width=0.45\linewidth]{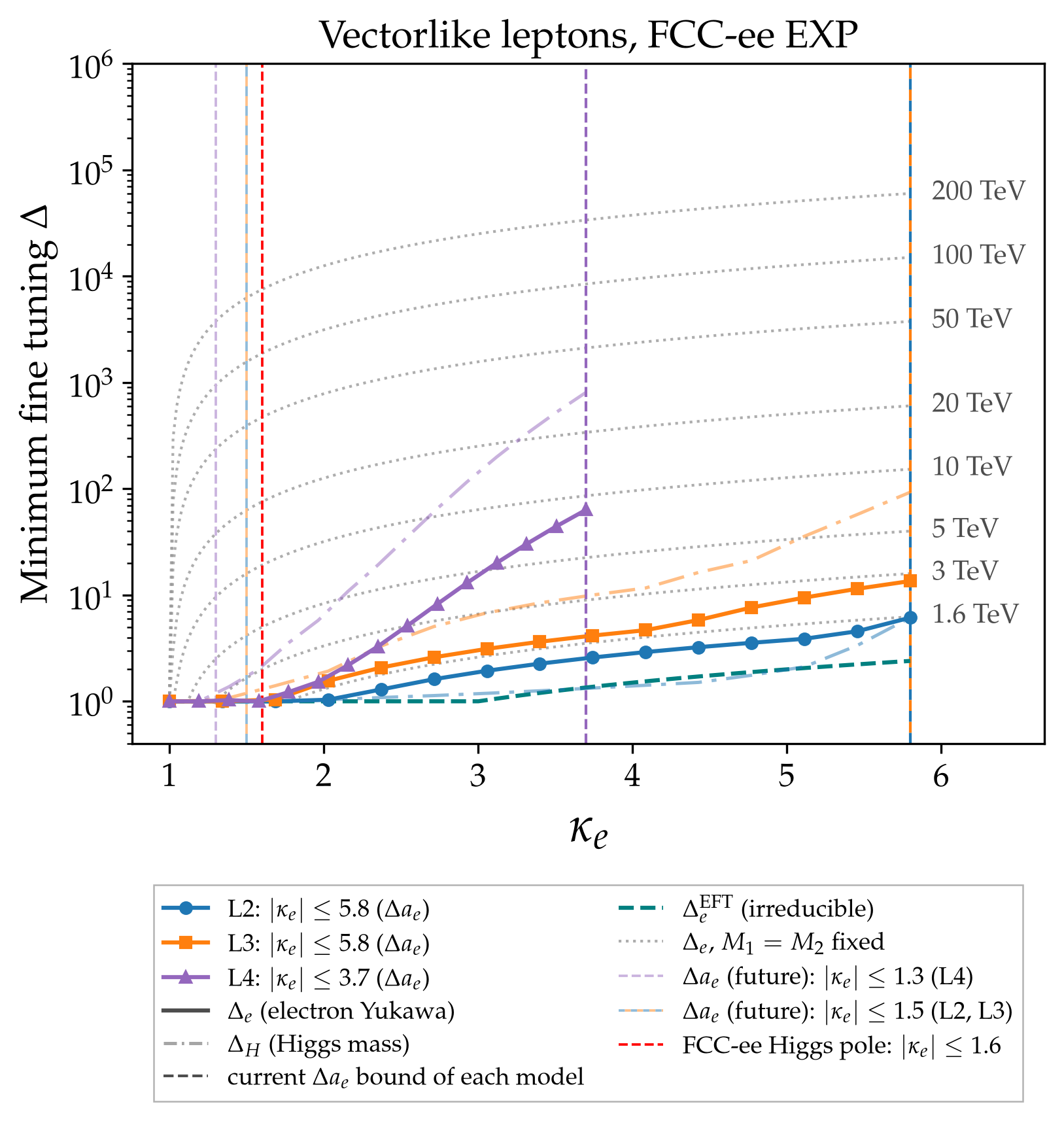}%
    }\hfill
    \raisebox{-0.5\height}{%
        \includegraphics[width=0.5\linewidth]{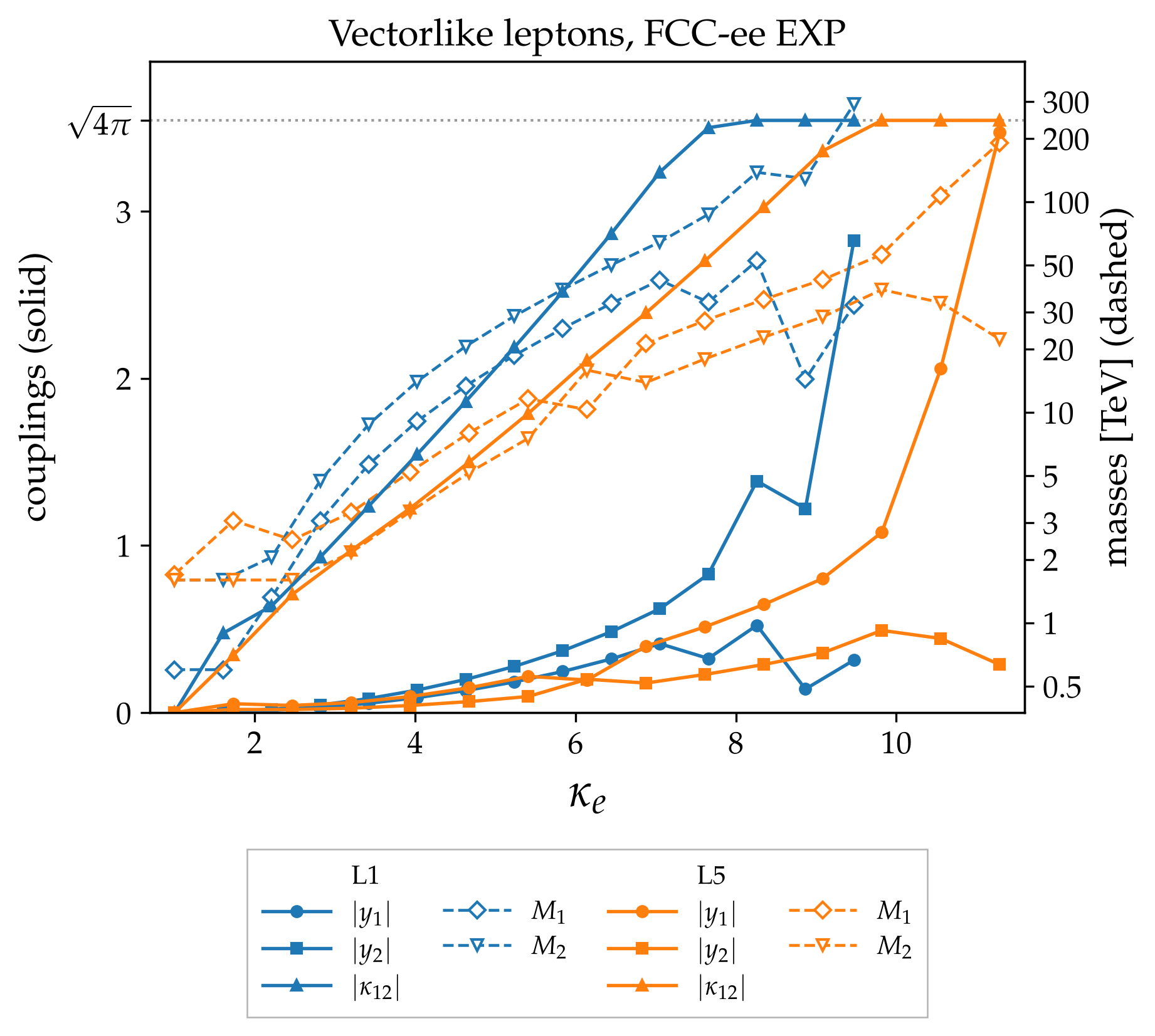}%
    }

    \caption{Minimum fine tuning in L2--L4 (left) and masses and couplings at the points of minimum fine tuning in L1 and L5 (right).}
    \label{fig:twoVLLcouplingsTuning}
\end{figure}

Finally, in the left panel of \cref{fig:twoVLLcouplingsTuning} we show the minimum fine-tuning curves for models L2-L4, analogous to those shown for L1 and L5 in \cref{fig:VLLtuning}. The right panel shows how the masses and couplings vary along the minimum fine-tuning curves for L1 and L5. As discussed in the main text, larger values of $\kappa_e$ require larger couplings and push the masses higher, increasing the tuning. Near $\kappa_e^{\max}$ the couplings approach the perturbative limit, and the end of each curve should be taken as indicative. The restriction on $M_1/M_2$ is active only in this region and does not affect our conclusions.

\subsection{Vectorlike lepton and scalar}
\label{supp:SL}

The lagrangians for models SL3-SL6 read
\begin{equation}
\begin{aligned}
-\mathcal L_{\rm SL3} \supset {}&
y_F\,\overline{F_L}H e_R
+y_\Xi\,\Xi^I\bar\ell_L T^I F_R
+\kappa_\Xi\,\Xi^I\overline{F_L}T^I F_R
+M_F\,\overline{F_L}F_R
+\mathrm{h.c.}
+\mu_\Xi\,\Xi^I H^\dagger T^I H
+\frac{M_\Xi^2}{2}\,\Xi^I\Xi^I,
\\[1mm]
-\mathcal L_{\rm SL4} \supset {}&
y_F\,\bar\ell_L T^I H F_R^I
+y_\Xi\,\Xi^I\overline{F_L^I}e_R
+\kappa_\Xi\,\epsilon^{IJK}\Xi^I\overline{F_L^J}F_R^K
+M_F\,\overline{F_L^I}F_R^I
+\mathrm{h.c.}
+\mu_\Xi\,\Xi^I H^\dagger T^I H
+\frac{M_\Xi^2}{2}\,\Xi^I\Xi^I,
\\[1mm]
-\mathcal L_{\rm SL5} \supset {}&
y_F\,\overline{F_L}\widetilde H e_R
+y_\Xi\,\Xi^I\bar\ell_L T^I F_R
+M_F\,\overline{F_L}F_R
+\mu_\Xi\,\Xi^{I\dagger}
\widetilde H^\dagger T^I H
+\mathrm{h.c.}
+M_\Xi^2\,\Xi^{I\dagger}\Xi^I,
\\[1mm]
-\mathcal L_{\rm SL6} \supset {}&
y_F\,\bar\ell_L T^I\widetilde H F_R^I
+y_\Xi\,\Xi^I\overline{F_L^I}e_R
+M_F\,\overline{F_L^I}F_R^I
+\mu_\Xi\,\Xi^{I\dagger}
\widetilde H^\dagger T^I H
+\mathrm{h.c.}
+M_\Xi^2\,\Xi^{I\dagger}\Xi^I,
\end{aligned}
\label{eq:SLexplicit}
\end{equation}
where $T^I=\sigma^I/2$ and $\widetilde H=i\sigma^2H^*$.
The scalar $\Xi$ is a real triplet of hypercharge zero in
SL3 and SL4 and a complex triplet of hypercharge one in
SL5 and SL6.
We choose real couplings and masses, and assume
lepton number is conserved, excluding Majorana masses
in SL6 and the $\Xi\ell_L\ell_L$ interaction in SL5 and SL6.
Scalar self-couplings and Higgs-triplet quartics do not
enter the additive electron threshold at the order
considered and are omitted from the displayed interactions.

\begin{figure}[!htb]
\centering
\centering
\begin{tikzpicture}[scale=0.87]
\begin{feynman}
\vertex (e)  at (-1.4,0) {$e_R$};
\vertex (vF) at (0,0);
\vertex (vX) at (3.0,0);
\vertex (l)  at (4.4,0) {$ \bar \ell_L$};
\vertex (h)  at (0,1.35) {$H$};
\vertex (q)  at (3.0,1.2);
\diagram*{
(e) -- [fermion] (vF),
(vF) -- [fermion, edge label'=$F$] (vX),
(vX) -- [fermion] (l),
(vF) -- [scalar] (h),
(vX) -- [scalar, edge label=$\Xi$] (q),
};
\draw[dashed] (3.0,1.85) circle (0.65);
\node at (4.0,2.1) {$H$};
\node at (-0.1,-0.45) {$y_F$};
\node at (3.1,-0.45) {$y_\Xi$};
\node at (3.55,1.0) {$\mu_\Xi$};
\end{feynman}
\end{tikzpicture}
\caption{Vanishing 1-loop tadpole for the SL3 model.}
\label{fig:SL-threshold-topologies}
\end{figure}
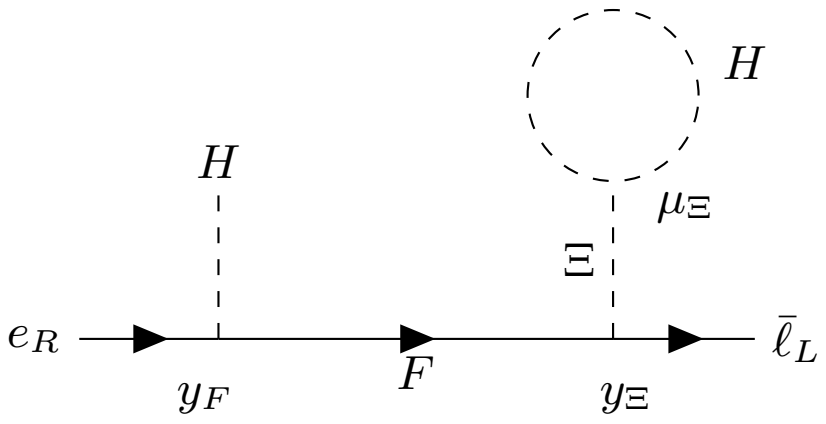

In \cref{tab:SLloopfunctions} we collect the explicit scalar and VLL representations, $c_{\rm SL}$ coefficients of \cref{eq:SL_matching} and 1-loop thresholds to $y_e ^{(0)}$ and to the scalar mass parameters. The additive 1-loop correction to $y_e^{(0)}$ follows from closing two Higgs legs
of the tree-level diagram.
Closing the two legs at the trilinear vertex gives a
triplet tadpole, which vanishes (\cref{fig:SL-threshold-topologies}). For a real triplet this
follows from $\mathrm{tr}\,T^I=0$, while for a complex
triplet the two Higgs fields cannot be contracted.
Only the triangle joining the
$y_F$ vertex to the trilinear contributes (\cref{fig:SLdiag:a}).
Neglecting the light Higgs mass and external momenta,
the relevant integral is
\begin{equation}
\begin{split}
    \mathcal T_\Xi(M_F,M_\Xi)
    &\equiv
    \mu^{2\epsilon}
    \int\frac{d^d k}{(2\pi)^d}
    \frac{M_F}
    {k^2(k^2-M_F^2)(k^2-M_\Xi^2)}
    = \frac{\mathcal T(M_F,M_\Xi)}{M_\Xi}
\end{split}
\label{eq:SL-triangle-integral}
\end{equation}
The ratio to the tree-level matching therefore yields
the same loop function in all four models,
\begin{equation}
    \mathcal F_{\rm SL}(M_F,M_\Xi)
    =
    \frac{3M_F^2M_\Xi^2}{M_F^2-M_\Xi^2}
    \log\frac{M_F^2}{M_\Xi^2}
    =
    3\mathcal F_{\rm vertex}(M_F,M_\Xi).
\end{equation}
For $M_F=M_\Xi=M$, this reduces to
$\mathcal F_{\rm SL}=3M^2$. These expressions have been cross-checked with \textsc{Matchete}~\cite{Fuentes-Martin:2022jrf}.

\begin{table}[!ht]
\centering
\renewcommand{\arraystretch}{2}
\begin{tabular}{c|c|c|l|l|l}
\toprule
Model & $(F,\Xi)$ & $c_{\rm SL}$
& $\mathcal F(M_F,M_\Xi)$
& $16\pi^2\,\delta m_H^2$
& $16\pi^2\,\delta M_\Xi^2$ \\
\midrule

SL3 &
$\left(\bm{2}_{-1/2},\bm{3}_{0}\right)$ &
$\frac14$ &
$\frac{3M_F^2M_\Xi^2}{M_F^2-M_\Xi^2}\log\frac{M_F^2}{M_\Xi^2}$ &
$-2|y_F|^2M_F^2L_F+\frac34\mu_\Xi^2L_\Xi$ &
$2|y_\Xi|^2M_F^2L_F-\frac12\mu_\Xi^2(L_\Xi+1)$
\\

SL4 &
$\left(\bm{3}_{-1},\bm{3}_{0}\right)$ &
$\frac14$ &
$\frac{3M_F^2M_\Xi^2}{M_F^2-M_\Xi^2}\log\frac{M_F^2}{M_\Xi^2}$ &
$-\frac32|y_F|^2M_F^2L_F+\frac34\mu_\Xi^2L_\Xi$ &
$4|y_\Xi|^2M_F^2L_F-\frac12\mu_\Xi^2(L_\Xi+1)$
\\

SL5 &
$\left(\bm{2}_{-3/2},\bm{3}_{1}\right)$ &
$\frac12$ &
$\frac{3M_F^2M_\Xi^2}{M_F^2-M_\Xi^2}\log\frac{M_F^2}{M_\Xi^2}$ &
$-2|y_F|^2M_F^2L_F+3\mu_\Xi^2L_\Xi$ &
$|y_\Xi|^2M_F^2L_F-\mu_\Xi^2(L_\Xi+1)$
\\

SL6 &
$\left(\bm{3}_{0},\bm{3}_{1}\right)$ &
$\frac12$ &
$\frac{3M_F^2M_\Xi^2}{M_F^2-M_\Xi^2}\log\frac{M_F^2}{M_\Xi^2}$ &
$-\frac32|y_F|^2M_F^2L_F+3\mu_\Xi^2L_\Xi$ &
$2|y_\Xi|^2M_F^2L_F-\mu_\Xi^2(L_\Xi+1)$
\\

\bottomrule
\end{tabular}
\caption{SL3-SL6 scalar and vectorlike lepton representations under
$SU(2)_L\times U(1)_Y$, tree-level matching coefficients
$c_{\rm SL}$ of \cref{eq:SL_matching}, loop functions
entering \cref{eq:generalUVtuning}, and 1-loop corrections to
the Higgs and triplet mass parameters in $\overline{\rm MS}$,
with $L_F=1+\log(\mu^2/M_F^2)$,
$L_\Xi=1+\log(\mu^2/M_\Xi^2)$ and $\mu$ the matching scale.
Fermion loops are evaluated at zero external momentum. The
$\mu_\Xi^2$ term in $\delta M_\Xi^2$ is evaluated at
$p^2=M_\Xi^2$, since it is infrared divergent at zero momentum.
Contributions of Higgs--triplet quartics are not included.
For $M_F=M_\Xi=M$, the loop function reduces to
$\mathcal F=3M^2$.
}
\label{tab:SLloopfunctions}
\end{table}

\subsection{Electrophilic 2HDM}
\label{supp:2HDM}

The lagrangian, in the basis in which the quadratic scalar terms are diagonal and in the CP-conserving limit, is
\begin{equation}
-\mathcal L\supset{}
M_\Phi^2\Phi^\dagger\Phi
+\Big[
y_e^{\rm (0)}\bar\ell_L H e_R
+y_e^\Phi\bar\ell_L\Phi e_R+\lambda_6(H^\dagger H)\Phi^\dagger H
+\lambda_7(\Phi^\dagger\Phi)\Phi^\dagger H
+\mathrm{h.c.}
\Big],
\label{eq:supp-2hdm-lagrangian}
\end{equation}
with all parameters real. Tree-level exchange of $\Phi$ gives
\begin{equation}
C_{eH}=\frac{y_e^\Phi\lambda_6}{M_\Phi^2}.
\end{equation}

The 1-loop threshold correction to $y_e^{(0)}$ are tadpoles following from closing two Higgs legs at the quartic vertex. Closing the two light Higgs fields at the $\lambda_6$ vertex is reproduced in the EFT by contracting the Higgs fields of $C_{eH}(H^\dagger H)\bar\ell_L He_R$, and therefore gives no hard threshold. The additive threshold instead comes from the $\lambda_7$ vertex (\cref{fig:SLdiag:b}), where a closed loop of the heavy doublet generates the quadratic mixing $\delta m_{\Phi H}^2\,\Phi^\dagger H+\mathrm{h.c.}$ Since $\Phi$ carries the quantum numbers of $H$, this mixing is allowed by gauge invariance and is quadratically sensitive to $M_\Phi$. The relevant integral is the one of \cref{eq:higgsBubble}.
Integrating the heavy field out with this mixing then gives
\begin{equation}
\delta y_e^{\rm (0)}
=
\frac{3y_e^\Phi\lambda_7}{16\pi^2}
\left(1+\log\frac{\mu^2}{M_\Phi^2}\right) \longrightarrow
\mathcal F_{\rm 2HDM}=-\frac{3\lambda_7}{\lambda_6}\,M_\Phi^2\left(1+\log\frac{\mu^2}{M_\Phi^2}\right).
\label{eq:supp-2hdm-yukawa-threshold}
\end{equation}
Unlike the vectorlike lepton models, the loop function depends on the quartic $\lambda_7$, which does not enter $C_{eH}$. A loop-sized $\lambda_7$ is technically natural: under a $\mathbb Z_2$ with $\Phi$ and $e_R$ odd, $y_e^\Phi$ is even while $y_e^{(0)}$, $\lambda_6$ and $\lambda_7$ are odd, so that $\lambda_7$ is regenerated only at 1-loop, $\lambda_7\sim\lambda_6\times\mathcal O(\lambda/16\pi^2)$, postponing the threshold to 2-loop order.

As an illustrative benchmark, consider $M_\Phi=2~\mathrm{TeV}$, $y_e^\Phi=-0.03$,
$\lambda_6=0.30$ and $\lambda_7=0.08$, for which we obtain
\begin{equation}
\kappa_e\simeq47.35,
\qquad
\frac{\delta m_e^{\rm UV}}{m_e}\simeq-15.52,
\qquad
\Delta_e^{\rm EFT}\simeq23.18.
\end{equation}
This illustrates that the Higgs-electron coupling can be
enhanced to almost fifty times its SM value by a TeV scale mediator
with perturbative couplings, while saturating the EFT minimum
for the electron-mass tuning.
The benchmark also satisfies the bound from LEP Bhabha scattering,
$M_\Phi/|y_e^\Phi|\gtrsim 2-3~\mathrm{TeV}$ (see e.g. \cite{Falkowski:2015krw}),
as well as FCC-ee projection $M_\Phi/|y_e^\Phi|\gtrsim 50~\mathrm{TeV}$ \cite{Greljo:2024ytg},
since $M_\Phi/|y_e^\Phi|\simeq 67~\mathrm{TeV}$.

\section{Light scalar singlet}
In this section we discuss the constraints on the light singlet model in more detail than for the heavy completions, whose phenomenology was already studied extensively in Refs.~\cite{Erdelyi:2025axy,Allwicher:2025mmc}.
The lagrangian contains, with real couplings in the CP-conserving limit,
\begin{align}
\begin{aligned}
    -\mathcal L \supset {}
    y_E\bar\ell_L H E_R+y_S S\bar E_L e_R
    +M_E\bar E_L E_R+\text{h.c.}
    +\tfrac{1}{2} m_S^2 S^2+\mu_{SH}S H^\dagger H - m_H^2|H|^2 + \tfrac{1}{2} \lambda_H|H|^4 .
\end{aligned}
\end{align}
The Higgs doublet and the real singlet are expanded around their vacuum
expectation values as
\begin{equation}
    H=
    \begin{pmatrix}
        G^+\\
        (v+\hat h+iG^0)/\sqrt2
    \end{pmatrix},
    \qquad
    S=s_0+\hat s,
\end{equation}
and the neutral states mix according to $h=c_\theta\hat h+s_\theta\hat s,
    s=-s_\theta\hat h+c_\theta\hat s$ 
where $h$ denotes the observed Higgs boson.
Integrating out the vectorlike lepton, the interaction lagrangian contains
\begin{equation}
    {\cal L}_{\rm eff}\supset
    -y_e ^{(0)} \,\bar\ell_L H e_R
    -c_5 S\,\bar\ell_L H e_R+\mathrm{h.c.},
    \qquad
    c_5= - \frac{y_Ey_S}{M_E}.
\end{equation}
The physical electron mass is therefore
\begin{equation}
    m_e=\frac{v}{\sqrt2}(y_e ^{(0)}+c_5 s_0)
\end{equation}
with $s_0 =-\mu_{SH} v^2/(2m_S^2)$ and $\mu_{SH} v = (m_h^2 - m_s^2) s_\theta c_\theta$ from the minimization of the scalar potential, and the couplings of the two physical scalars to electrons reading
\begin{equation}
    g_{hee}=\frac{m_e}{v}\kappa_e,
    \qquad
    g_{see}=
    \frac{m_e}{v}
    \frac{c_\theta\kappa_e-1}{s_\theta}.
    \label{eq:couplings_singlet}
\end{equation}
with $c_5=\sqrt2m_e ( \kappa_e-c_\theta)/( v^2 s_\theta)$.

\paragraph{Direct searches}
At hadron colliders the singlet is produced through the usual Higgs production
modes, rescaled by the mixing,
\begin{equation}
    \sigma(pp\to s)=s_\theta^2\,\sigma_{\rm SM}(m_s),
\end{equation}
with $\sigma_{\rm SM}$ the SM Higgs cross section at $m_h\to m_s$~\cite{LHCHiggsCrossSectionWorkingGroup:2016ypw}.
All partial widths of $s$ into SM states are those of a SM-like Higgs boson of mass $m_s$ rescaled by $s_\theta^2$, while the coupling of \cref{eq:couplings_singlet} fixes the dielectron width,
\begin{equation}
    {\rm BR}(s\to X)=\frac{s_\theta^2\,\Gamma_{\rm SM}(m_s\to X)}{\Gamma_s},
    \qquad
    {\rm BR}(s\to e^+e^-)=\frac{\Gamma(s\to e^+e^-)}{\Gamma_s},
    \qquad
    \Gamma(s\to e^+e^-)\simeq \frac{g_{see}^2\,m_s}{8\pi},
\end{equation}
with $\Gamma_s=s_\theta^2\,\Gamma^{\rm tot}_{\rm SM}(m_s)+\Gamma(s\to e^+e^-)$ and $\Gamma_{\rm SM}$ taken from Ref.~\cite{LHCHiggsCrossSectionWorkingGroup:2016ypw}. 

For LHC, we compare the
predicted $\sigma\times{\rm BR}$ with the published 95\% CL upper limits of the
searches for heavy scalars in the $ZZ$~\cite{ATLAS:2020tlo,CMS:2026xbb} and
$WW$~\cite{ATLAS:2017uhp,CMS:2022bcb} final states and of the search for a dilepton resonance produced in
association with a vector boson or a top pair~\cite{CMS:2024ulc}. The narrow-width approximation
$\Gamma_s/m_s<1\%$ holds throughout the allowed region.

The SM Higgs constrains the model in two ways. All its
ordinary couplings are rescaled by $c_\theta$ while the electron Yukawa is
enhanced, therefore the measured
signal strengths~\cite{ATLAS:2022vkf,CMS:2026zxu} bound $\theta$ almost
independently of $\kappa_e$, while the usual electron Yukawa searches directly constrain $\kappa_e$.

Direct production of $s$ followed by $s\to e^+e^-$ yields a narrow
dielectron resonance, a signature that is not covered by any dedicated search in
most of our mass range. For $m_s>200$~GeV we apply the dilepton limits of ~\cite{CMS:2021ctt}, derived for a spin-1 resonance, which is conservative for a scalar; for $m_s<150$~GeV we recast the
$h\to e^+e^-$ analysis of Ref.~\cite{CMS:2022urr}. No inclusive search actually covers
the window $150<m_s<200$ GeV, where sensitivity comes only from the associated production search \cite{CMS:2024ulc}.

For the HL-LHC we use the official ATLAS+CMS projection ~\cite{ATLAS:2025eii}. In particular, $\sigma(pp\to s\to ZZ)$ gives the
strongest upper bound on $\theta$ at every mass. For the searches sensitive to the electron coupling, namely
$h\to e^+e^-$~\cite{CMS:2022urr,ATLAS:2019old}, the associated-production dilepton search~\cite{CMS:2024ulc} and our dielectron recast, no
official projection exists and we rescale the expected limits by
$\sqrt{138~{\rm fb}^{-1}/3~{\rm ab}^{-1}}$. This gives
$\kappa_e\lesssim112$ from $h\to e^+e^-$, while the other two exclude an intermediate range of $\theta$ for $m_s\lesssim160$~GeV.

At FCC-ee, $s$ can be produced directly in $e^+e^-\to\gamma s$ at $\sqrt{s}=163, 240$ and $365\,\mathrm{GeV}$, and in $e^+e^-\to hs$ and $e^+e^-\to Zs$ at $\sqrt{s}=365\,\mathrm{GeV}$. The first two are enhanced at small mixing, by $g_{see}$ and $c_5$ respectively, and bound $\theta$ from below with radiative return being the strongest wherever it has reach. The third bounds $\theta$ mainly from above. Since no dedicated FCC-ee analysis exists for these channels in our mass range \cite{Altmann:2025feg,Desai:2026bix}, we perform the three simplified analyses ourselves,  stressing the results are just indicative and dedicated experimental studies should be performed to take them more seriously.

\begin{figure}[!ht]
    \centering
    \includegraphics[width=0.48\linewidth]{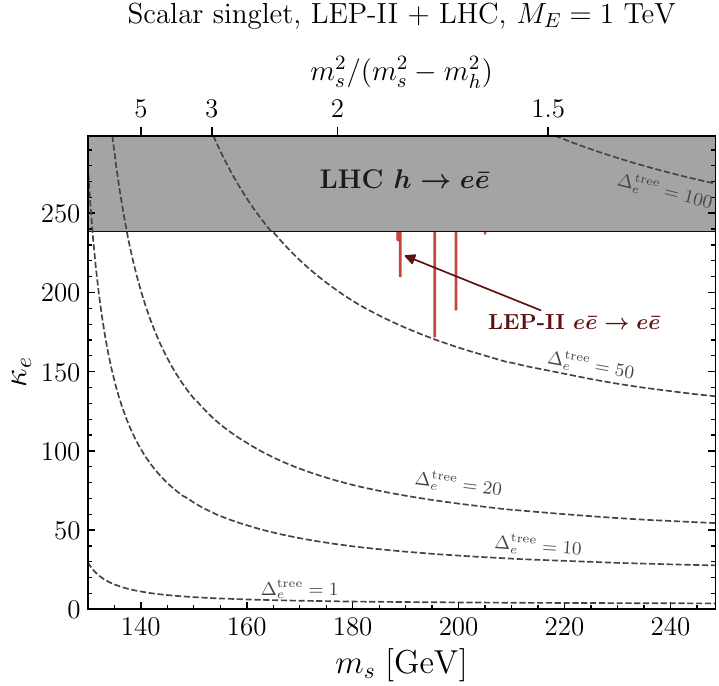}\hfill
    \includegraphics[width=0.48\linewidth]{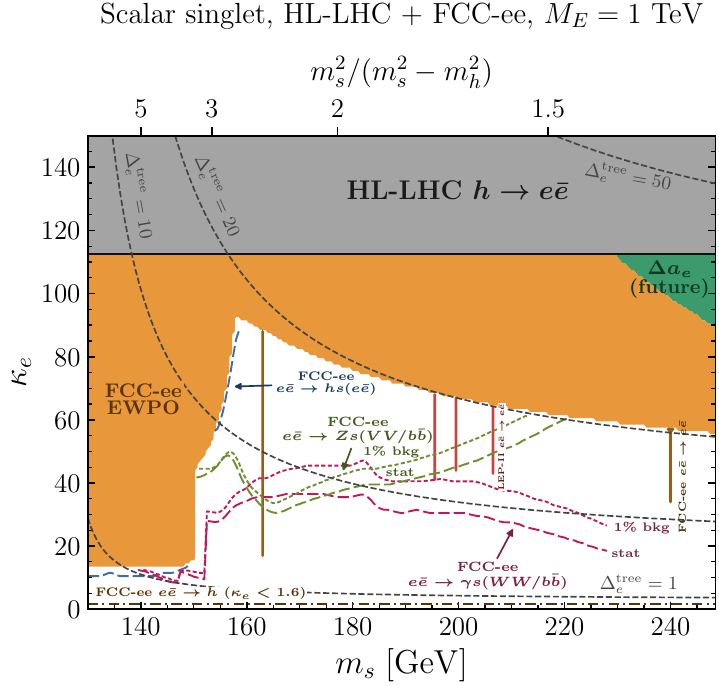}
    \caption{Constraints on the light singlet model in the $(m_s,\kappa_e)$ plane for $M_E=1$~TeV, with current (left) and projected HL-LHC and FCC-ee (right) data. The white region admits at least one mixing angle $\theta$ consistent with all constraints. Each shaded region is labeled by the constraint that excludes the last allowed mixing angles, applying the constraints in the order: (HL-)LHC searches, $\Delta a_e$, LEP Bhabha scattering for current data, and FCC-ee $\sigma_{ZH}$, EWPO, Bhabha scattering. Dashed colored lines show our estimates of the FCC-ee direct searches, with long (short) dashes assuming a background known exactly (to $1\%$). Dashed gray contours show the tree-level electron mass tuning. The upper axis gives the degeneracy $m_s^2/(m_s^2-m_h^2)$.}
    \label{fig:singlet_mkappa}
\end{figure}

In $e^+e^-\to hs$ with $s\to e^+e^-$, the contact interaction $-\mathcal{L} \supset g_{hsee} h s \bar e e $,
\begin{equation}
    g_{hsee}
    =
    \frac{m_e}{v^2}
    \frac{\kappa_e-c_\theta}{s_\theta}
    (c_\theta^2-s_\theta^2),
\end{equation}
dominates the production amplitude.
The rate entering the search is $\sigma(e^+e^-\to hs)\times \,{\rm BR}(s\to e^+e^-)$.
At small $\theta$, the contact production grows as
$\kappa_e^2/\theta^2$ and the dielectron branching ratio increases as well. This makes the
channel particularly sensitive to the lower end of the allowed mixing
range.
To estimate the reach of this search, our analysis follows the recoil mass analyses of
Refs.~\cite{Li:2025kjy,Wang:2020lkq}: we look for $e^+e^-$ pairs with
$|m_{ee}-m_s|<2\% \, m_s$, motivated by $1\%$ $m_{ee}$ smearing, and recoil mass within $10$~GeV of $m_h$, requiring visible recoil activity. With
$|\cos\theta_e|<0.95$ and $E_e>5$~GeV the acceptance is roughly
$0.9$, to which we apply an identification efficiency of $0.95$ per electron. The leading background is $e^+ e^- \to e^+ e^- f \bar f, e^+ e^-  h$ with $m_{f \bar f} \sim m_h$, leading to $\approx 220-540$ events, calculated with MadGraph5\_aMC@NLO \cite{Alwall:2014hca}, so that a point is within reach at $95\%$ CL once it predicts more than about $30$-$40$ signal events. Since the expected background is a few hundred events, a background
normalization uncertainty at percent level, typical of FCC-ee analyses \cite{Li:2025kjy,Giappichini:2026vlg}, has no effect on this channel, and we show a single line in \cref{fig:singlet_mkappa,fig:singlet_mtheta_future}.

A stronger lower bound on $\theta$ comes from radiative return, $e^+e^-\to\gamma s$, where $s$ is radiated from the electron with the coupling $g_{see}$ of \cref{eq:couplings_singlet}. For a photon with $|\cos\theta_\gamma|<c$,
\begin{equation}
    \sigma(e^+e^-\to\gamma s)
    =
    \frac{\alpha\, g_{see}^2}{2s}\,
    \frac{1+\frac{m_s^4}{s^2}}{1-\frac{m_s^2}{s}}\,
    \log\frac{1+c}{1-c}\,.
\end{equation}
In the region allowed by other constraints, $s$ decays mostly through its Higgs mixing to SM particles, so that the rate entering the search, $\sigma(e^+e^-\to\gamma s)\times{\rm BR}(s\to WW,b\bar b)$, grows as $\kappa_e^2/\theta^2$ and bounds $\theta$ from below. The scalar appears as a peak in the mass recoiling against the photon, and we tag it with $s\to W(\ell\nu)W(q\bar q')$, $\ell=e,\mu$, and $s\to b\bar b$. The topology is that of $e^+e^-\to h\gamma$, studied for FCC-ee in \cite{Herrmann:2026exd}, whose photon energy resolution, $3\%/\sqrt{E_\gamma}\oplus1\%$, we adopt. We require $E_\gamma>10$~GeV, $|\cos\theta_\gamma|<0.95$ and a recoil mass within $1.5$ standard deviations of $m_s$, the resolution at $\sqrt s=240$~GeV being $1.1$ ($0.5$)~GeV for $m_s=160$ ($200$)~GeV. Additional collinear radiation from the beams lowers the efficiency of this window from $0.87$ to about $0.5$. Including the acceptance of the decay products, identification efficiencies of $0.95$ for the photon and the lepton and of $0.70$ per $b$ jet, the overall efficiencies are $\approx0.3$--$0.4$ for the semileptonic mode and $\approx0.2$ for $b\bar b$. The irreducible backgrounds $\gamma\ell\nu q\bar q'$ and $\gamma b\bar b$, computed at tree level with MadGraph5\_aMC@NLO~\cite{Alwall:2014hca} with the same selection, amount at $\sqrt s=240$~GeV to $0.7$ ($1.8$, $3.8$)$\,\times10^{4}$ and $9$ ($7$, $6$)$\,\times10^{3}$ events, respectively, for $m_s=160$ ($180$, $228$)~GeV. With backgrounds this large, their normalization is very important: at $m_s=180$~GeV the semileptonic mode is within reach at $95\%$~CL with about $270$ signal events if the background is known exactly, and $450$ for $1\%$ uncertainty as in \cite{Herrmann:2026exd}. Both cases are shown as dashed lines in \cref{fig:singlet_mkappa,fig:singlet_mtheta_future}. The $365$~GeV run adds little, the cross section being $4$ to $20$ times smaller with a quarter of the luminosity. Below $m_s\simeq150$~GeV the reach comes from the $WW$ run, where the softer photon gives a larger cross section and a sharper recoil mass, while above 230~GeV the photon becomes too soft in the $ZH$ run. The decay $s\to ZZ$ and the dilepton mode of $WW$ are left out, as they would add few events. The $4q$ mode of $WW$ would add many, but besides the irreducible $\gamma+4q$ it receives a QCD background, $\gamma q\bar q$ with additional jets, whose estimate requires a dedicated analysis. The decay $s\to e^+e^-$, which technically dominates at the smallest mixing, is of little use in this search, since radiative Bhabha scattering gives a background of $10^6$-$10^7$ events in the dielectron mass window at $\sqrt s=240$~GeV.

At larger mixing, the most relevant channel is $e^+e^-\to Zs$ followed by $s\to WW,ZZ,b\bar b$.\footnote{The decay-independent search in the mass recoiling against a leptonic $Z$, performed for the ILC at $500$~GeV~\cite{Wang:2020lkq}, can be recast to FCC-ee from the $ZH$ analysis of Ref.~\cite{Li:2025kjy}. It bounds $s_\theta^2\lesssim0.01$--$0.2$ in our mass range, against $s_\theta^2\lesssim0.006$ from the HL-LHC and the FCC-ee measurement of $\sigma(ZH)$, and is therefore not competitive.}
Its cross section is $\sigma(e^+e^-\to Zs)=s_\theta^2\,\sigma_{ZH}^{\rm SM}(s,m_s)+\sigma_{Zs}^{(e)}$, where $\sigma_{Zs}^{(e)}\propto g_{see}^2$ comes from radiation of $s$ from the electron, as in radiative return, and its interference with Higgsstrahlung is suppressed by the electron mass. Higgsstrahlung dominates at large $\theta$, where the signal scales as $s_\theta^2$, while the second term matters at small $\theta$ and large $\kappa_e$. For $m_s>\sqrt{s}-m_Z\simeq149$~GeV only the $365$~GeV run contributes. Since restricting to leptonic $Z$ decays leaves too few events at this energy, we tag the $Z$ in all its visible decays, with the selection efficiency of Ref.~\cite{Li:2025kjy}, and look for a bump within $10$~GeV of $m_s$ in the invariant mass of the remaining system, requiring either four visible decay products ($s\to WW\to 4q$ and $s\to ZZ\to 4q,2q2\ell,4\ell$) or two $b$-tagged jets ($s\to b\bar b$, with efficiency $0.70$ per $b$ jet). Including the branching fractions, the acceptance and an $8$~GeV mass resolution, the overall efficiencies are $\approx0.16$, $0.21$ and $0.20$, respectively. The electroweak backgrounds, $Zb\bar b$, $WWZ$ and $t\bar t$, computed as above, amount to $2$--$3\times10^{3}$ events for $m_s\gtrsim155$~GeV, and a point is within reach at $95\%$~CL for about $90$--$115$ ($100$--$130$) signal events for a background known exactly (to $1\%$). As for the $4q$ mode omitted in $\gamma s$, these hadronic final states also receive QCD backgrounds ($Zq\bar q$, $WW$ and $q\bar q$ with additional jets) whose estimate requires a dedicated analysis. The resulting curve, shown in \cref{fig:singlet_mkappa,fig:singlet_mtheta_future}, is thus an optimistic benchmark that constrains $\theta$ from above, complementing radiative return.

\paragraph{EWPO}
Integrating out the VLL generates at tree-level $[C_{H\ell}^{(1)}]_{11}=[C_{H\ell}^{(3)}]_{11} = - |y_E|^2/4M_E^2 \equiv  - r_E^2/4$, which shifts the coupling of the $Z$ to left-handed electrons and alone sets $|y_E| \lesssim 10^{-2}$ for $M_E=1$ TeV at FCC-ee.
The $E$-$S$ loop shifts the coupling of the $Z$ to right-handed electrons via
\begin{equation}
    [C_{He}]_{11} \simeq  -\frac{7}{72}\,\frac{g'^2 |y_S|^2}{16\pi^2 M_E^2}
\end{equation}
for $m_s\ll M_E$. In addition, the $s$-$h$ mixing shifts the oblique parameters $S$ and $T$ by $s_\theta^2$ times the difference of the SM Higgs contributions evaluated at $m_s$ and $m_h$~\cite{Barger:2007im,Grimus:2008nb}.
We include all these effects, obtained from the complete 1-loop matching~\cite{Fuentes-Martin:2022jrf}, in a fit to the $Z$- and $W$-pole observables of the FCC-ee ``EXP'' scenario~\cite{Greljo:2026ewo}.
We require $\Delta\chi^2<7.81$ with respect to the minimum, corresponding to $95\%$ CL for the four parameters $(r_E,y_S,\theta,m_s)$ minus the fixed $\kappa_e$ constraint (the fit also includes the universal gauge loops of $E$). Note that since $\kappa_e$ and $\theta$ only fix the product $|c_5|=r_E|y_S|$, a point of our plots is allowed if this holds for some $r_E$ and $y_S$ with that product.

For our benchmark $M_E=1~{\rm TeV}$, the non-universal shifts of the electron couplings give in the full fit $r_E|y_S|\lesssim0.02~{\rm TeV}^{-1}$ at small mixing, where $S$ and $T$ are negligible. Note that the tree-level and 1-loop terms shift $R_e$ in opposite directions, so the fit crucially relies also on forward-backward asymmetries, especially $A_{FB}^b$. At the edge of the allowed region $r_E\simeq0.011$-$0.015~{\rm TeV}^{-1}$ and $|y_S|\simeq0.8$-$1.3$.
The oblique corrections tighten the bound at larger mixing and mass; alone, they give $\theta \lesssim 0.13$ ($0.08$) for $m_s=160$ ($240$) GeV.
With current data the 1-loop terms play no role, and the tree-level term alone gives $r_E \lesssim 0.17~{\rm TeV}^{-1}$ at $95\%$ CL.

Another indirect effect is the rescaling of the $Zh$ cross section due to the $s-h$ mixing, which sets the universal bound $\theta \lesssim 0.08$ at FCC-ee \cite{Li:2025kjy}.

\paragraph{Bhabha scattering}
Bhabha scattering receives a tree-level contribution from direct $s$ exchange. We retain the full
propagators
and recast the differential Bhabha measurements of LEP \cite{ALEPH:2013dgf} and projected FCC-ee fermion pair production rates \cite{Greljo:2024ytg}.  Since
$g_{see}\simeq(m_e/v)(\kappa_e-1)/\theta$ at small mixing, this constraint
bounds $\theta$ from below. Contact terms from mixed $S-E$ loops are of order $g'^2|y_S|^2/(16\pi^2M_E^2)$ and thus negligible once the bound on $y_S$ from the $Z$ pole is imposed.

\paragraph{Electron MDM} For the chirally-enhanced contribution from
the vectorlike lepton and the two scalar mass eigenstates, we find
\begin{equation}
    \Delta a_e ^{(1)}= -
    \frac{m_e^2}{8\pi^2v^2}\,
    c_\theta(\kappa_e-c_\theta)
    \left[
        F_a\!\left(\frac{M_E^2}{m_h^2}\right)
        -
        F_a\!\left(\frac{M_E^2}{m_s^2}\right)
    \right], \quad F_a(x)=
    \frac{3x-4x^2+x^3+2x\log x}{2(x-1)^3}.
    \label{eq:singletae_1loop}
\end{equation}
The two scalar contributions cancel for $m_s=m_h$; specifically, for
$M_E\gg m_{h,s}$ one obtains
\begin{equation}
    \Delta a_e  ^{(1)} \simeq -
    \frac{m_e^2}{16\pi^2v^2}\,
    (\kappa_e-1)\,
    \frac{m_s^2-m_h^2}{M_E^2}.
\end{equation}
For fixed $M_E$, the constraint becomes stronger as $m_s$
moves away from $m_h$ and as $\kappa_e$ increases, with a negligible dependence on $\theta$.

At 2-loops, diagrams in which $h$ or $s$ couples once to the electron and to a top, $W$ or $Z$ loop give
\begin{equation}
\Delta a_e^{(2)}=(c_\theta\kappa_e-1)\,\big[\bar a(m_h)-\bar a(m_s)\big]\,,
\end{equation}
where $\bar a(m)$ is the two-loop contribution of a scalar of mass $m$ with SM couplings, which we obtain from the complete 2HDM result of \cite{Cherchiglia:2016eui} in the limit where the charged scalar decouples. This term does not decouple with $M_E$ and is opposite in sign to \cref{eq:singletae_1loop}; for $M_E=1$ TeV it amounts to 20-45\% of it.

As for the heavy NP models, we require $|\Delta a_e|<6.6\times10^{-13}$, which does not constrain the parameter space shown. For the future we assume a tenfold improvement, $|\Delta a_e|<6.6\times10^{-14}$.

\paragraph{Naturalness}
The physical electron mass, including the finite 1-loop threshold
correction, is
\begin{equation}
    \frac{\sqrt{2} m_e}{v}
    =
    y_e^{(0)}+c_5 s_0
    +\frac{c_5 M_E^2}{16\pi^2v}\,
    c_\theta s_\theta\,F_{\rm th},
\end{equation}
where
\begin{equation}
    F_{\rm th}=
    \frac{m_h^2}{M_E^2-m_h^2}\log\frac{m_h^2}{M_E^2}
    -
    \frac{m_s^2}{M_E^2-m_s^2}\log\frac{m_s^2}{M_E^2}.
\end{equation}
The tuning is generally dominated by the tree-level cancellation between
$y_e^{(0)}$ and the singlet vev contribution,
\begin{equation}
\delta_S\equiv\frac{c_5s_0}{(\sqrt2 m_e/v)}
=\frac{(\kappa_e-c_\theta)\,c_\theta}{2}\,\frac{m_s^2-m_h^2}{m_S^2}
\simeq\frac{\kappa_e-1}{2}\left(1-\frac{m_h^2}{m_s^2}\right),
\end{equation}
with $m_S^2=c_\theta^2m_s^2+s_\theta^2m_h^2$. Since the singlet enters $m_e$ only through
$s_0\propto\mu_{SH}/m_S^2$, the sensitivities at fixed $v$ are
\begin{equation}
\frac{\partial\log m_e}{\partial\log p}
=\left(1-\delta_S,\;\delta_S,\;\delta_S,\;-\delta_S\right),
\qquad p=\left(y_e^{(0)},\,c_5,\,\mu_{SH},\,m_S^2\right) \quad  \longrightarrow \quad \Delta_e^{\rm tree}=\max\left(|\delta_S|,|1-\delta_S|\right).
\end{equation}
Note how bringing $m_s$ close to $m_h$ lowers $\delta_S$ at fixed $\kappa_e$
without introducing any new sensitivity in $m_e$. The price of this degeneracy appears
instead in the mixing angle,
\begin{equation}
\frac{\partial\log s_\theta}{\partial\log m_S^2}
=-\,c_\theta^2\,\frac{m_S^2}{m_s^2-m_h^2}
\simeq-\frac{m_s^2}{m_s^2-m_h^2},
\end{equation}
which sets the Higgs coupling at fixed $m_e$,
$\kappa_e \propto c_5s_\theta$. The product of this sensitivity
with $\delta_S$ gives back $(\kappa_e-1)/2$, the cancellation inferred
from $O_{eH}$.

The finite 1-loop term is typically subleading.  In particular, the
contributions of $h$ and $s$ enter with opposite signs and cancel for
$m_s=m_h$. Moreover, for $M_E\gg m_{h,s}$ the apparent $M_E^2$
enhancement is canceled by the loop function,
$F_{\rm th}\sim m_{h,s}^2/M_E^2$ up to logs.

Finally, we also account for the naturalness of the scalar sector.
The heavy vectorlike lepton induces a threshold correction to the singlet
mass parameter,
\begin{equation}
\delta m_S^2=\frac{|y_S|^2M_E^2}{4\pi^2}\left(1+\log\frac{\mu^2}{M_E^2}\right).
\end{equation}
The analogous correction to the Higgs
mass, proportional to $|y_E|^2$, as well as the tuning associated with
scalar mixing, are subleading in the parameter region considered. We
restrict our analysis to $m_s>m_h$ and $M_E=1$~TeV; together with the
bounds on $|y_S|$ discussed above, the singlet mass tuning remains
subdominant in the region shown.

\begin{figure}[!ht]
    \centering
    \includegraphics[width=0.75\linewidth]{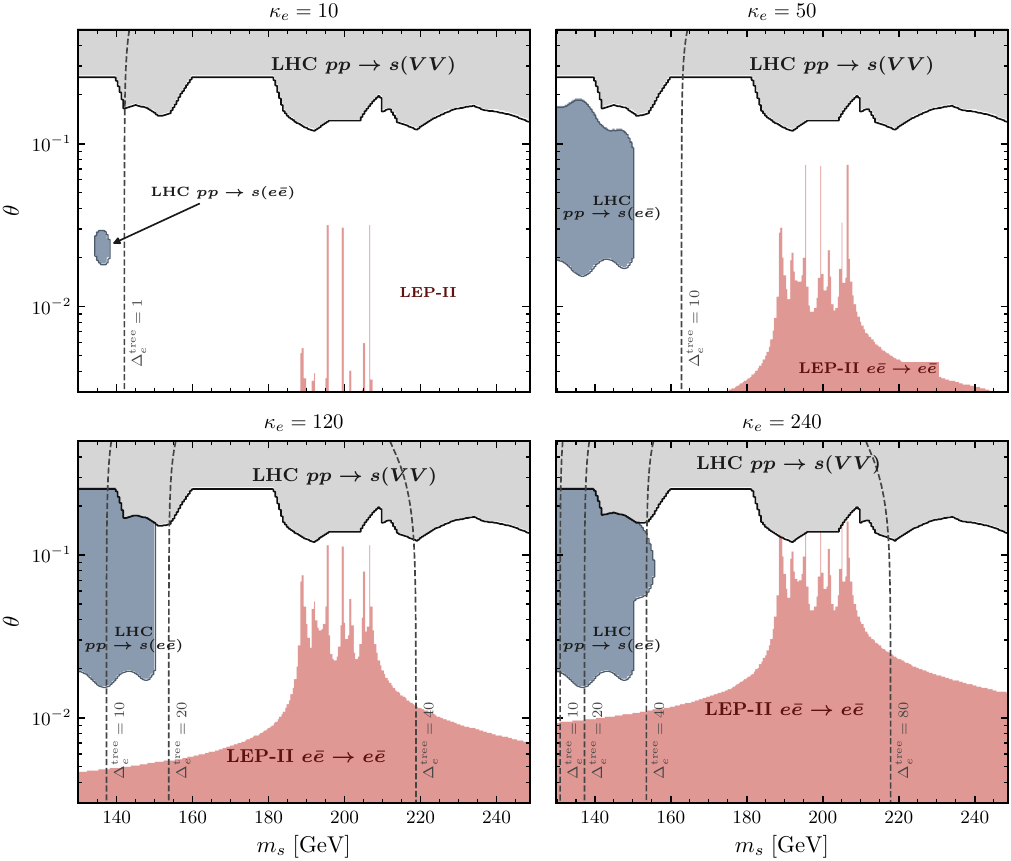}
    \caption{Current constraints on the light singlet model in the $(m_s,\theta)$ plane for $M_E=1$~TeV and fixed values of $\kappa_e$. Shaded regions are excluded by the indicated probe.}
    \label{fig:singlet_mtheta_current}
\end{figure}

\begin{figure}[!ht]
    \centering
    \includegraphics[width=0.75\linewidth]{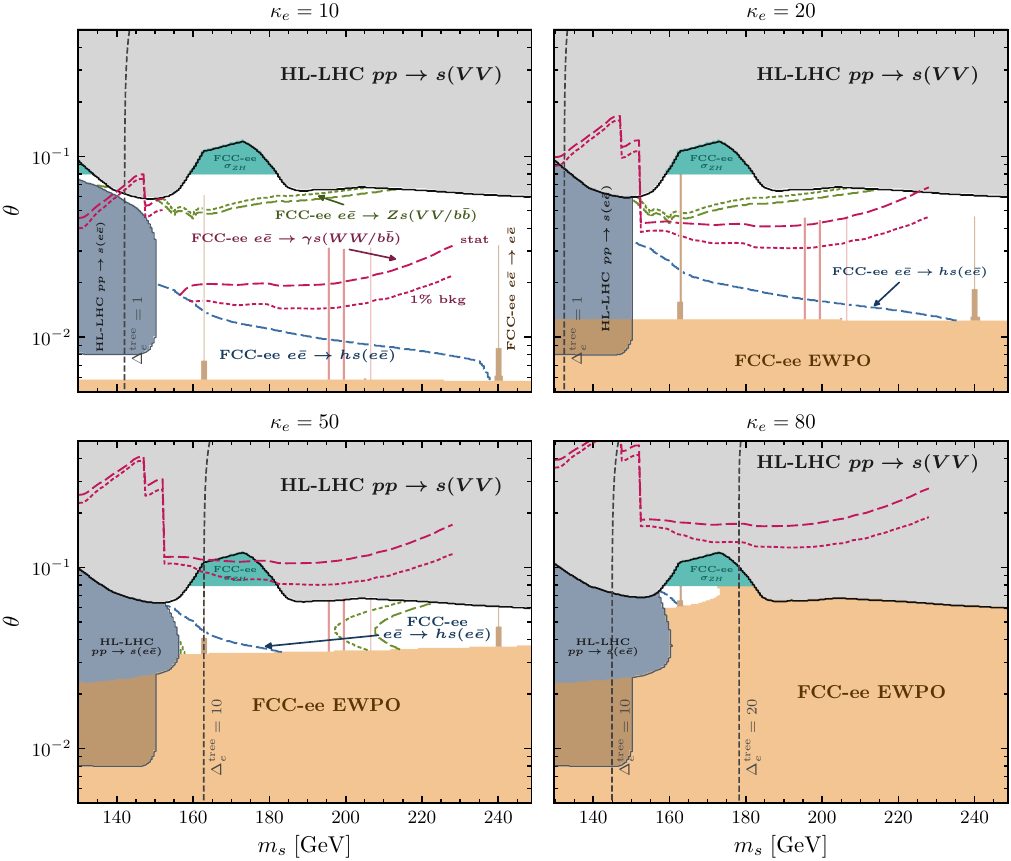}
    \caption{As in \cref{fig:singlet_mtheta_current}, for the projected HL-LHC and FCC-ee constraints. Dashed lines show our estimates of the reach of the FCC-ee direct searches: for $e^+e^-\to\gamma s$ and $e^+e^-\to Zs$, long (short) dashes assume a background known exactly (to $1\%$). The $\gamma s$ and $hs$ searches reach the mixings below their lines. The $Zs$ search reaches those above its line for $\kappa_e=10$ and $20$, all but the parts bounded by its lines for $\kappa_e=50$, and the whole region for $\kappa_e=80$.}
    \label{fig:singlet_mtheta_future}
\end{figure}

We collect all the bounds in Figs.~\ref{fig:singlet_mkappa}, \ref{fig:singlet_mtheta_current} and~\ref{fig:singlet_mtheta_future}. Figure~\ref{fig:singlet_mkappa} shows the region of the $(m_s,\kappa_e)$ plane that admits at least one allowed mixing angle, for present and projected constraints. The dashed lines show the reach of each direct search alone, applied after all other constraints. Figures~\ref{fig:singlet_mtheta_current} and~\ref{fig:singlet_mtheta_future} show the individual constraints in the $(m_s,\theta)$ plane for fixed values of $\kappa_e$, which identify the probe that closes each region. Note that we have taken $\kappa_e>0$: the results for $\kappa_e<0$ follow from the replacement $\kappa_e-1\to-(|\kappa_e|+1)$.

\end{document}